\documentclass[11pt,letterpaper,onecolumn]{article}
\usepackage[T1]{fontenc}
\usepackage[utf8]{inputenc}
\usepackage{lmodern,microtype}
\AtBeginDocument{\DeclareFontShape{T1}{lmr}{m}{scit}{<->ssub*lmr/m/scsl}{}}
\usepackage{graphicx}
\usepackage[margin=1in]{geometry}
\usepackage{amsmath,amssymb,amsthm,mathtools}
\usepackage{booktabs,array,enumitem}
\usepackage{algorithm}
\usepackage[noend]{algpseudocode}
\usepackage{needspace,etoolbox}
\usepackage{xcolor,tikz}
\usetikzlibrary{fit,backgrounds,positioning}
\usepackage[numbers,sort&compress]{natbib}
\usepackage{refcount}
\usepackage[hidelinks]{hyperref}
\hypersetup{allbordercolors=black}
\hypersetup{pdftitle={Exact Minimum Fractional-Cover Separator in FPT Time},pdfauthor={Batya Kenig}}
\setlist{itemsep=0.25em,topsep=0.4em}
\providecommand{\Description}[1]{}
\AtBeginEnvironment{theorem}{\Needspace{8\baselineskip}}
\AtBeginEnvironment{lemma}{\Needspace{8\baselineskip}}
\makeatletter
\providecommand{\theHALG@line}{}
\renewcommand{\theHALG@line}{\thealgorithm.\arabic{ALG@line}}
\makeatother
\algrenewcommand{\algorithmiccomment}[1]{%
  \hfill{\scriptsize%
    \texttt{$\triangleright$~#1}}}
\newtheorem{theorem}{Theorem}
\newtheorem{lemma}[theorem]{Lemma}
\newtheorem{proposition}[theorem]{Proposition}
\newtheorem{corollary}[theorem]{Corollary}
\newcommand{\restatedheading}{}
\newtheorem*{restatedresult}{\restatedheading}

\theoremstyle{definition}
\newtheorem{definition}[theorem]{Definition}
\theoremstyle{plain}

\newcommand{\eat}[1]{}
\newcommand{\cost}{\rho_H^*}
\newcommand{\LL}{\mathsf L}
\newcommand{\RR}{\mathsf R}
\newcommand{\OPT}{\mathrm{OPT}}
\newcommand{\one}{\boldsymbol 1}

\newcommand{\nodes}{\textup{\texttt{V}}}
\newcommand{\edges}{\textup{\texttt{E}}}
\newcommand{\set}[1]{\mathord{\{#1\}}}
\newcommand{\eqdef}{\mathrel{\stackrel{\textsf{\tiny def}}{=}}}
\newcommand{\Hedges}{\mathcal{E}}
\newcommand{\sminus}{\scalebox{0.75}[1.0]{$-$}}

\makeatletter
\newcommand{\proofanchor}[2]{\phantomsection\def\@currentlabel{\getrefnumber{#1}}\label{#2}}
\newenvironment{proofresult}[4][]
  {\renewcommand{\restatedheading}{#2~\ref{#3}}%
   \begin{restatedresult}[#1]\proofanchor{#3}{#4}}
  {\end{restatedresult}}
\makeatother

\title{Exact Minimum Fractional-Cover Separator in FPT Time}
\author{Batya Kenig}
\date{}

\begin{document}
\maketitle

\begin{abstract}
Let $Q$ be a join query, and suppose that each input relation has at
most $M$ tuples. In evaluating $Q$ using a tree decomposition, each
child passes its parent a table of distinct tuples on the variables
$S$ common to both bags. For a fixed query, the worst-case size of
this table is $\Theta(M^{\rho_H^*(S)})$, where $\rho_H^*(S)$ is the
fractional edge-cover cost of $S$ in the query hypergraph $H$.

We study the problem of finding a separator of minimum fractional
edge-cover cost subject to a bound $k$ on its cardinality.
The problem is NP-hard even for binary relations. Given two vertices
of a hypergraph of incidence-list size $N$, we find a separator between
them of minimum fractional edge-cover cost, together with an optimal
fractional cover, or determine that no such separator exists, in $2^{O(k^2\log(k+2))}N^2\log^2 N$ bit operations.
For unspecified terminals the bound increases by a factor of $N$.
Both algorithms are deterministic and allow arbitrary rank and degree.
To our knowledge, these are the first algorithms for the two variants
that run in $k^{O(k^2)}N^{O(1)}$ time.

We use our separator algorithm to speed up Razgon's
algorithm for approximating fractional hypertree width.
For a fixed bound on this width, Razgon's running time depends doubly
exponentially on the maximum number of variables in an atom.
We reduce this dependence to a single exponential with a nearly quadratic
exponent. We also improve the width bound by one.
\end{abstract}

\section{Introduction}

Tree decompositions are central to the efficient evaluation of
join queries~\cite{GroheMarx2014,EmptyHeaded}. They specify how
to split a query into smaller subqueries and how to combine
their results. In this paper, we study the problem of choosing the
variables shared by these subqueries. This choice affects both the
time and the memory required to evaluate the query.

The join consists of all assignments satisfying the query's \emph{atoms}
$R(x_1,\ldots,x_a)$, each requiring the assigned tuple to belong to $R$.
Its \emph{query hypergraph} $H$ has one vertex in $\nodes(H)$ per variable
and one hyperedge in $\Hedges(H)$ per atom, consisting of its variables.
A \emph{tree decomposition} of $H$ assigns a set of variables, called
a \emph{bag}, to each node of a tree. Each hyperedge lies in a bag.
The bags containing each variable form a nonempty connected subtree.

How much time does it take to evaluate a query using a given tree
decomposition? Suppose each input relation has at most $M$ tuples.
For each bag $B$, we join all input relations \emph{projected} onto
their variables in $B$. The join
size depends on how the hyperedges cover $B$.
A \emph{fractional edge cover} of a variable set $X$ assigns nonnegative weights
to the hyperedges of $H$ so that the weights of the hyperedges
containing each $v\in X$ sum to at least one. The minimum total
weight is the \emph{fractional edge-cover cost} $\rho_H^*(X)$.
By the AGM bound~\cite{AtseriasGM13}, the join associated with
bag $B$ contains at most $M^{\rho_H^*(B)}$ tuples.
Worst-case optimal join algorithms~\cite{NPRR2012} compute this join
in time $\widetilde{O}(M^{\rho_H^*(B)})$, where $\widetilde{O}$
hides polylogarithmic factors.

Let $T$ be a fixed tree decomposition of $H$. Its \emph{fractional width}
$w$ is the maximum fractional edge-cover cost over all bags of $T$.
The join of the bag relations is \emph{acyclic} since $T$ is a join tree for them. Using Yannakakis'
algorithm~\cite{Yannakakis1981} to join them, we compute the result
$Q(D)$ of a fixed join query $Q$ returning all its variables on a database
$D$ in time $\widetilde{O}(M^w+|Q(D)|)$~\cite{JoglekarPR2016,EmptyHeaded}.
The minimum fractional width over all tree decompositions of $H$
is its \emph{fractional hypertree width}
$\mathrm{fhw}(H)$~\cite{GroheMarx2014,LanzingerRU2026,HeYu2024}.
\newcommand{\messageSizeStatement}{%
Root the tree at an arbitrary bag. In the bottom-up pass, each child
passes its parent a table of tuples on the variables $S$
common to the two bags. The worst-case size of this table is
$\Theta(M^{\rho_H^*(S)})$%
}
What determines the size of the tables passed between
bags in Yannakakis' algorithm? \messageSizeStatement{} (\hyperref[app:message-size]{Appendix~\ref*{app:preliminaries}}).

Removing the edge between child and parent splits the join of the bag relations into two
subqueries sharing exactly $S$, since the bags containing each variable
form a connected subtree. Assume each subquery in every such split has
a variable of its own. Then $S$ is a \emph{separator} of $H$.
A \emph{Boolean} query asks whether the join is nonempty. For such
queries, when each bag uses the worst-case optimal join algorithm
\emph{Generic Join}, the exponent of $M$ in the plan's space bound
is the maximum $\rho_H^*(S)$ over all separators $S$ between adjacent
bags, or zero if there is only one bag~\cite{DeedsEtAlPODS26}. Thus, to keep intermediate tables small,
we seek decompositions whose separators have small fractional edge-cover cost. Smaller intermediate tables can reduce hash-table construction
time~\cite{BekkersNVW2025}, cache misses~\cite{BalkesenTAO2013},
and communication costs between sites~\cite{BernsteinChiu1981}.

In this paper, we give an exact algorithm for finding a separator
of minimum fractional edge-cover cost among all separators of
size at most $k$. Our algorithm is \emph{fixed-parameter tractable} (FPT) in
$k$ alone. Its running time is $f(k)N^{O(1)}$ for a computable
function $f$ and input hypergraph size $N$. Thus, given a bound on the number of shared variables,
we can find a split, if one exists, that minimizes the exponent of $M$ in the worst-case
size of the table passed between the two subqueries in Yannakakis' algorithm~\cite{Yannakakis1981}.

Building on previous work of Marx, O'Sullivan, and Razgon~\cite{MOR},
we organize the \emph{primal graph} of $H$, in which two variables are
adjacent if they occur in a common atom, into a sequence of at most
$|\nodes(H)|$ overlapping pieces. We show that each piece shares at most
$2k+2$ variables with all the other pieces combined. As we process the
pieces in order, the number of choices we must distinguish on these
shared variables depends only on $k$. We also prove that every hyperedge
lies wholly in some piece. Thus, even when a separator spans many pieces,
we can check locally which of its vertices a single hyperedge can cover
together. These properties let us search recursively within pieces and
combine the results by dynamic programming to find a separator of minimum
fractional edge-cover cost among all separators of size at most $k$,
together with an optimal fractional cover.

\paragraph{Constructing tree decompositions of small fractional width.}
When recursively splitting a query along a separator $S$, the
bag connecting the resulting pieces must contain $S$. Hence,
$\rho_H^*(S)$ is a lower bound on the fractional width of the
resulting decomposition. Consequently, several algorithms for
constructing tree decompositions of small fractional width
rely on finding separators of small fractional edge-cover cost.
For example, Marx's algorithm~\cite{Marx2009} keeps track of a set
of variables that must occur together in a bag. It tries different
ways of dividing this set into two groups and searches for a
separator of small fractional edge-cover cost between them.
Korchemna et al.~\cite{KorchemnaLSSX2024} seek \emph{balanced} separators
that limit the total weight of hyperedges meeting each remaining component
under a given fractional cover. One variant of RALPH minimizes the
separator's fractional edge-cover cost subject to balance and the
requirement that it include a vertex outside the set being covered~\cite{Ralph}.

Razgon's algorithm for approximating fractional hypertree
width~\cite{Razgon} also relies on finding separators of small fractional edge-cover cost.
Given a target width $b\ge1$, it constructs a tree decomposition
of fractional width at most $4b+1$ or correctly reports that
$\mathrm{fhw}(H)>b$. Let $r$ be the \emph{rank} of $H$, the
maximum number of distinct variables in an atom. Merely writing out
Razgon's formula for the separator test~\cite[Lemma~15]{Razgon}
takes $2^{2^{\Omega(r)}}$ time (Appendix~\ref{app:fhw}).
Using our separator algorithm, we reduce the running time of the
entire construction to
$2^{O(r^2\log(r+2))}N^{O(1)}$ for any fixed rational $b\ge1$.
By avoiding both the construction and the evaluation of this formula,
we remove a major obstacle to a practical implementation of Razgon's
algorithm. We also improve the width  from $4b+1$ to $4b$
(Theorem~\ref{thm:fhw-approx}).
\paragraph{The problem.}
A set $S$ of vertices of hypergraph $H$ is a \emph{separator} of $H$
if the vertices outside $S$ can be partitioned into two nonempty
sets $L,R$ such that no hyperedge intersects both.
Every such separator induces a tree decomposition with bags
$L\cup S$ and $R\cup S$, whose intersection is $S$.
For two distinct vertices $s,t$, called \emph{terminals}, $S$ is
an \emph{$s,t$-separator} of $H$ if such a partition exists with $s\in L$
and $t\in R$. It is \emph{minimal} if no proper subset separates
$s$ from $t$.

Given a hypergraph $H$, two terminals $s,t$, and an integer $k\ge0$,
\textsc{Minimum Fractional-Cover Separator} asks for an
$s,t$-separator $S$ minimizing $\rho_H^*(S)$ subject to $|S|\le k$,
together with an optimal fractional cover of $S$, or a report
that no such separator exists.
In the \emph{global problem}, no terminals are specified, and we
minimize over all separators of size at most $k$. Since every
separator separates some pair of vertices, taking the cheapest
solution over all pairs solves the global problem.

Both optimization problems are NP-hard even when every hyperedge
has size two.

\newcommand{\hardnessStatement}{%
Given a hypergraph $H$, distinct terminals $s,t$, and
nonnegative integers $k,b$, deciding whether $H$ has an
$s,t$-separator $S$ such that $|S|\le k$ and $\rho_H^*(S)\le b$
is NP-complete. The same holds for the global problem.
Both statements hold even when every hyperedge has size two.%
}
\begin{proposition}[Hardness]\label{prop:uncapped-hardness}
\hardnessStatement
\end{proposition}

Indeed, an algorithm for either optimization problem would solve
the corresponding decision problem by comparing the cost of the
returned separator with $b$.
In \hyperref[app:separator-hardness]{Appendix~\ref*{app:preliminaries}},
we prove Proposition~\ref{prop:uncapped-hardness} by showing that the reductions of Samer and Szeider~\cite{SamerSzeider}
for \emph{integral} covers, which count the hyperedges chosen to
cover the separator, remain valid for fractional covers.

\paragraph{Our results.}
Given a set $S\subseteq \nodes(H)$, we can test whether it is a separator of $H$ and, if so,
compute $\rho_H^*(S)$ by linear programming~\cite{Schrijver1986}
in $N^{O(1)}$ time, where
$N\eqdef |\nodes(H)|+|\Hedges(H)|+\sum_{e\in\Hedges(H)}|e|$ is the
\emph{incidence-list size} of $H$. Thus, for $k\ge1$, examining all $N^{O(k)}$
sets of at most $k$ vertices takes $N^{O(k)}$ time. Even if we consider only
minimal $s,t$-separators, there are too many to test individually.
For every fixed $k\ge 2$, an $n$-vertex graph can have $\Theta(n^k)$
minimal $s,t$-separators of size exactly $k$~\cite{MilanicPivac2021}.

\newcommand{\baselineStatement}{%
The \emph{treewidth reduction technique} of Marx, O'Sullivan, and
Razgon~\cite{MOR} yields a $2^{2^{O(k^2)}}N^{O(1)}$-time algorithm
for \textsc{Minimum Fractional-Cover Separator}%
}
\baselineStatement{} (Proposition~\ref{vtwo:baseline} in Appendix~\ref{vtwo:app-baseline}).
Our main result reduces the dependence on $k$ in this bound to $2^{O(k^2\log(k+2))}$.
The polynomial factor in the bit-complexity bound is $N^2\log^2 N$ for specified terminals
(Theorem~\ref{thm:main}) and $N^3\log^2 N$ for the global problem (Corollary~\ref{cor:unspecified-terminals}).

\newcommand{\mainSeparatorStatement}{%
Given a hypergraph $H$ of size $N$, distinct terminals $s,t$, and an integer $k\ge 0$,
there is a deterministic algorithm that uses $2^{O(k^2\log(k+2))}N^2\log^2 N$ bit operations.
If an $s,t$-separator of size at most $k$ exists, the algorithm returns a
minimal $s,t$-separator $S$ that minimizes $\rho_H^*(S)$ among all $s,t$-separators of
size at most $k$, together with an optimal rational fractional cover of $S$ by hyperedges
of $H$. Otherwise it reports infeasibility.
}
\begin{theorem}[Minimum fractional-cover separator]\label{thm:main}
\mainSeparatorStatement
\end{theorem}

For the global problem, it suffices to separate each of
$\min\{k+1,|\nodes(H)|\}$ arbitrarily chosen vertices from every
other vertex in turn. Indeed, every separator of size at most $k$ leaves
at least one chosen vertex in one connected component and some
other vertex in another.
\newcommand{\unspecifiedTerminalsStatement}{%
Given a hypergraph $H$ of size $N$ and an integer $k\ge 0$, there is a
	deterministic algorithm that uses $2^{O(k^2\log(k+2))}N^3\log^2 N$ bit
	operations. If $H$ has a separator of size at most $k$, the algorithm
	returns a separator $S$ that minimizes $\rho_H^*(S)$ among all
	separators of size at most $k$, together with an optimal rational
	fractional cover of $S$. Otherwise, it reports infeasibility.%
}
\begin{corollary}[Unspecified terminals]\label{cor:unspecified-terminals}
\unspecifiedTerminalsStatement
\end{corollary}
We defer the straightforward proof based on Theorem~\ref{thm:main} to \hyperref[proof:unspecified-terminals]{Appendix~\ref*{app:templates}}.

\newcommand{\fhwApproximationStatement}{%
Let $H$ be a hypergraph of size $N$ and rank at most $r$, where $r\ge1$, and
let $b>0$ be a rational number of binary encoding length $\ell$.
A deterministic algorithm using Theorem~\ref{thm:main} constructs
a tree decomposition of fractional width at most $4b$ or correctly
reports that $\mathrm{fhw}(H)>b$ in
$2^{O((br)^2\log(br+2))}(N+\ell)^{O(1)}$ bit operations.%
}
\paragraph{Approximating fractional hypertree width.}
We next explain how we use Theorem~\ref{thm:main} to improve
Razgon's algorithm for approximating fractional hypertree width.
For a width budget $b>0$, Razgon's algorithm~\cite[Theorem~11]{Razgon}
constructs a tree decomposition of fractional width at most $4b+1$
or correctly reports that $\mathrm{fhw}(H)>b$, in time
$f(\lceil b\rceil,r)N^{O(1)}$ for a computable function $f$.

To decide how to split the query, Razgon's algorithm calls a procedure
to solve the following separation problem. Given two or three
disjoint groups of variables, is there a separator disjoint from the groups,
of fractional edge-cover cost at most $b$, whose removal leaves no
path between variables in different groups? Razgon expresses this test as a logical formula
and uses Courcelle's theorem to evaluate it on an auxiliary
graph~\cite[proof of Theorem~10]{Razgon}. For $b\ge1$, merely writing
out the formula as given in~\cite[Lemma~15]{Razgon} takes doubly
exponential time in $r$ (see Appendix~\ref{app:fhw}).

We show that a small change in how Razgon divides the variables
into groups lets us use just two groups. 
We represent each group by one terminal and apply
Theorem~\ref{thm:main}. The bound $k=\lfloor br\rfloor$
suffices because covering each separator vertex requires one unit
of coverage and each unit of hyperedge weight contributes at
most $r$ units. By also requiring the
separator to contain a variable of the connected set being split,
we improve the width bound from $4b+1$ to $4b$.

\begin{theorem}[Fractional hypertree-width approximation]\label{thm:fhw-approx}
\fhwApproximationStatement\par
\noindent\textup{The proof is in \hyperref[proof:fhw-approx]{Appendix~\ref*{app:fhw}}.}
\end{theorem}

\paragraph{Overview of the algorithm.}
The separator algorithm of Theorem~\ref{thm:main} combines two ideas.
First, we separate the computation of optimal fractional covers
from the search for separators. The linear program for computing
the fractional edge-cover cost of a separator has one variable
per hyperedge of $H$. Using the linear programming results of
Lau, Ravi, and Singh~\cite{LRS}, we show that every separator
with $1\le p\le k$ vertices and finite cover cost has an optimal
fractional cover assigning positive weight to at most $p$
hyperedges. These weights are rational with a common denominator
of at most $p!$ (Lemma~\ref{vtwo:sparse}).
For a nonempty separator, the $q$ hyperedges of positive weight
define a binary $p\times q$ incidence \emph{template matrix}
($q\le p\le k$) whose rows represent separator vertices and whose
columns specify which vertices belong to a common hyperedge.
Each template has at most $k^2$ entries, giving $2^{O(k^2)}$
templates to consider. To compute the cost of a template, we
minimize the sum of its nonnegative column weights subject to
the marked columns in each row having total weight at least one.
This linear program has at most $k$ variables and depends only
on the template. Thus, we can compute optimal weights for all
templates in $2^{O(k^2\log(k+2))}$ bit operations, independently
of $N$. Section~\ref{vtwo:sec-templates} shows that for every
nonempty separator $S$ of size at most $k$ admitting a fractional
cover, $\rho_H^*(S)$ equals the minimum cost of a template whose
incidence requirements $S$ satisfies.

Second, for a fixed template $A\in \set{0,1}^{p\times q}$, we seek to assign a different vertex to each row of $A$ so that the assigned vertices form an $s,t$-separator. For each column, some hyperedge of $H$ must contain the vertices assigned to all rows marked $1$ in that column. In the \emph{primal graph} of $H$, two vertices are adjacent if they belong to a common hyperedge. Using a sequence of $s,t$-separators of minimum cardinality~\cite{MOR}, we organize the primal graph into overlapping pieces (Section~\ref{vtwo:structure-section}). Each piece shares at most $2k+2$ vertices with all preceding pieces combined. Every hyperedge lies entirely in some piece, so we can check the requirement for each column within one piece.

To find a separator that satisfies the template, we search recursively inside each piece and combine choices that agree on the vertices shared by adjacent pieces (Section~\ref{vtwo:search-section}). Each recursive step allows one fewer vertex beyond the minimum needed to separate the terminals of that subproblem, so the recursion has depth at most $k$ (Section~\ref{vtwo:runtime}).

\section{Separators and fractional covers}\label{vtwo:sec-model}
Let $H$ be a finite hypergraph with vertices $\nodes(H)$ and hyperedges
$\Hedges(H)$. Each $e\in\Hedges(H)$ has a distinct identifier and an
\emph{incidence list} of its vertices, even if two lists coincide.
Let $N\eqdef |\nodes(H)|+|\Hedges(H)|+\sum_{e\in\Hedges(H)}|e|$ be the incidence-list size.
Identifiers use $O(\log N)$ bits. We count the bit cost of addressing, reading, and
writing entries in random-access memory, and allow $O(L^2)$ bit
operations for arithmetic on $L$-bit integers. \eat{We handle inputs with
fewer than two vertices separately, as they admit no separator.}

Graphs are undirected unless stated otherwise. For a graph $F$ write
$\nodes(F),\edges(F)$ for its vertex and edge sets, $F[D]$ for the subgraph
induced by $D$, and $F\sminus D=F[\nodes(F){\setminus}D]$. In $H\sminus D$
we delete $D$ and replace each hyperedge $e$ by $e{\setminus}D$, retaining its identifier.

A vertex is \emph{incident} to an edge or hyperedge if it belongs to it.
Distinct vertices sharing an edge or hyperedge are \emph{adjacent}, or
\emph{neighbors}. The \emph{primal graph} $G$ of $H$ has the same
vertices and adjacencies as $H$. The \emph{boundary} $N_F(X)$ consists
of the vertices outside $X$ with a neighbor in $X$.

A \emph{walk} is a sequence of vertices with consecutive vertices adjacent,
specifying a common hyperedge at each step in a hypergraph. A \emph{path}
is a walk without repeated vertices. Its length is the number of steps, possibly zero.
A $u,v$-path has endpoints $u,v$ and its other vertices are \emph{internal}.
If one exists, $v$ is \emph{reachable} from $u$ and the two are
\emph{connected}. Otherwise they are \emph{disconnected}. A \emph{connected component}, or \emph{component}, is a maximal nonempty set of pairwise connected vertices.

Fix two distinct vertices $s,t$ called the \emph{terminals}. Any other vertex
is a \emph{nonterminal}. In either a hypergraph or a graph, an
$s,t$-\emph{separator} is a set of nonterminals whose deletion disconnects
$s$ from $t$. An $s,t$-separator is \emph{minimal} (inclusion-wise) if none
of its proper subsets separates the terminals. A \emph{minimum} separator has
the fewest vertices. For a graph $F$ with terminals $a,b$, write
$\kappa_{a,b}(F)$ for this minimum size, or $\infty$ if no separator exists.

Deleting $D$ from $H$ preserves precisely the adjacencies of $G\sminus D$.
Thus $H$ and its primal graph have the same $s,t$-separators, and hence
the same minimal ones (Proposition~\ref{prop:primal-separators}).

A \emph{fractional cover} of a vertex set $S$ in hypergraph $H$ assigns each
hyperedge $e\in \Hedges(H)$ a weight $y_e\geq0$ such that $\sum_{e\ni
v}y_e\geq1$ for every $v\in S$. Its total weight is $\sum_e y_e$. The
\emph{fractional-cover cost} $\cost(S)$ is the minimum total weight of a
cover of $S$, or $\infty$ if no cover exists. Every minimal $s,t$-separator
has finite cost. Restoring any one of its vertices creates an $s,t$-path
through that vertex in $G$, so it belongs to an original hyperedge.
Also, $S'\subseteq S$ implies
$\cost(S')\le\cost(S)$ since every cover of $S$ covers $S'$.
We test separation in $G$ and compute cover costs using the original
hyperedges of $H$.

For $m\ge1$, write $[m]=\{1,\ldots,m\}$. Given a map $f:A\to B$ and
sets $X\subseteq A$ and $Y\subseteq B$, write $f|_X$ for the restriction
of $f$ to $X$, $f(X)=\{f(x):x\in X\}$ and $f^{-1}(Y)=\{x\in A:f(x)\in Y\}$.

\section{From covers to templates}\label{vtwo:sec-templates}
Let $S$ be a separator of size $p$. A hypergraph may have arbitrarily many
hyperedges meeting $S$. How many of them do we need in an optimal cover of $S$?

\begin{lemma}[Sparse optimal cover]\label{vtwo:sparse}
	Every set of $p>0$ vertices with finite cover cost has an optimal cover
	that assigns positive weight to at most $p$ hyperedges. Its weights have
	the form $y_e=\frac{n_e}{D}$, where $D$ is a common positive integer
	denominator and each $n_e$ is a nonnegative integer. The denominator
	and each numerator are at most $p!$ and use $O(p\log(p+2))$ bits.
\end{lemma}
\begin{proof}
The $p$ covering constraints $\sum_{e\ni v}y_e\geq1$ and the
nonnegativity constraints $y_e\ge0$ are feasible by hypothesis, and
the total weight is bounded below by zero. By Lau, Ravi, and
Singh~\cite[Lemmas~2.1.2--2.1.3]{LRS}, we can choose an optimal cover
determined uniquely by the constraints that hold with equality.
Let $e_1,\ldots,e_q$ be the hyperedges of positive weight.
Setting all other weights to zero,
we get one equation $\sum_{i:\,v\in e_i}y_{e_i}=1$ for each vertex $v$
receiving exactly one unit of weight. These equations determine
$y_{e_1},\ldots,y_{e_q}$ uniquely.
For example, on a triangle, summing the three covering inequalities
counts each edge weight twice, giving a lower bound of $3/2$.
Equality requires each pair of weights to sum to one, forcing all three
weights to equal $1/2$. In general, determining $q$ weights uniquely
requires $q$ linearly independent equations. Each of the $p$ vertices
contributes at most one, so $q\le p$.

These $q$ independent equations have zero--one coefficients and right-hand sides equal
to one. By Cramer's rule, the numerators and a common denominator are,
up to sign, determinants of $q\times q$ zero--one matrices. Each has
absolute value at most $q!\le p!\le p^p$, giving the claimed bit bound.
Alon, Tuza, and Voigt~\cite[Section~2]{ATV} use the same determinant
argument for covers by sets of pairwise nonadjacent vertices.
\end{proof}

We describe the incidences needed to cover the separator by a
\emph{template}, i.e., a binary $p\times q$ matrix $A$ with
$1\leq q\leq p\leq k$ and a $1$ in every row and
column. Each row stands for a distinct vertex of the proposed separator.
Column $j$ requires one original hyperedge to contain all vertices
whose rows belong to $A_j\eqdef\set{i\in[p]:A_{ij}=1}$.
\begin{definition}[Realization of a template]\label{def:template-realization}
A vertex set $S\subseteq\nodes(H)$ \emph{realizes} $A\in \set{0,1}^{p\times q}$ if there exist a bijection
$\alpha:[p]\to S$ and a map $\beta:[q]\to\Hedges(H)$ such that
$\alpha(A_j)\subseteq\beta(j)$ for every $j\in[q]$. Such a pair $(\alpha,\beta)$
is a \emph{realization} of $A$ on $S$, and $\beta(j)$ \emph{witnesses} column $j$.
If $S$ is an $s,t$-separator, the pair is a \emph{full realization} of $A$.
\end{definition}
A zero entry leaves the incidence unrestricted, and several columns may use the same witness.
Let $x_j$ be the weight of column $j$ and $\one$ the all-ones column
vector. The value of $A$ is
\begin{equation}\label{vtwo:gamma}
 \gamma(A)\eqdef\min\Bigl\{\sum_{j=1}^{q}x_j: x\geq0,\ Ax\geq\one\Bigr\}.
\end{equation}
That is, $\gamma(A)$ is the fractional-cover cost of the rows when
the hyperedges are the sets $A_j$. By Lemma~\ref{vtwo:sparse}, to compute
$\gamma(A)$ it suffices to try the column weights $x_j=n_j/D$ with a
common integer denominator $1\le D\le p!$ and integer numerators
$0\le n_j\le p!$, and minimize the total weight subject to $Ax\geq\one$.

Using the edges of a triangle as columns gives the template
\begin{equation}\label{vtwo:triangle-template}
 A=\begin{pmatrix}1&1&0\\1&0&1\\0&1&1\end{pmatrix},
 \qquad A_1=\{1,2\},\quad A_2=\{1,3\},\quad A_3=\{2,3\}.
\end{equation}
Its value is $3/2$. Observe that a separator \hyperref[def:template-realization]{realizing}
$A$ may cost less. If one hyperedge contains all three vertices, it
witnesses all three columns and the separator has cost $1$.

\begin{lemma}[Template reduction]\label{vtwo:reduction}
For every nonempty set $S\subseteq \nodes(H)$ of at most $k$ vertices that admits a
fractional cover, $\cost(S)=\min\{\gamma(A): S\text{ \hyperref[def:template-realization]{realizes} }A\}$.
\end{lemma}
\begin{proof}
Let $(\alpha,\beta)$ be a realization of $A$ on $S$
(Definition~\ref{def:template-realization}). Choose weights $x_j$ attaining
$\gamma(A)$ in~\eqref{vtwo:gamma}. Assign each hyperedge $e$ the sum of
the weights $x_j$ for which $\beta(j)=e$. By the row constraints, every
vertex of $S$ receives at least one unit of weight. Hence
$\cost(S)\le\gamma(A)$.
Conversely, take an optimal fractional cover of $S$ with at most $|S|$
positive weights (Lemma~\ref{vtwo:sparse}). Each such hyperedge meets $S$,
since otherwise setting its weight to zero gives a cheaper cover. We form a
column for each such hyperedge, marking its vertices in $S$. Each row has
a $1$ since its vertex is covered. Thus $S$ \hyperref[def:template-realization]{realizes}
this template, and the cover weights satisfy every row at total weight $\cost(S)$.
\end{proof}

Every $s,t$-separator contains a minimal $s,t$-separator of no greater cost. Suppose
the terminals are connected and admit a separator of size at most $k$.
The optimum is then the minimum of $\gamma(A)$ over all templates $A$
\hyperref[def:template-realization]{realized} by a minimal separator of
size at most $k$. Every minimal separator realizing a template of that
value is optimal by Lemma~\ref{vtwo:reduction}. There are at most
$\sum_{p=1}^k\sum_{q=1}^p 2^{pq}=2^{O(k^2)}$ candidate matrices.

\section{The optimization algorithm}\label{vtwo:sec-outer}
We can compute $\gamma(A)$ without looking at $H$. It remains to find
an $s,t$-separator realizing $A$. To this end, \textsc{MinCostSeparator}
(Algorithm~\ref{vtwo:outer}) constructs the primal graph $G$ of $H$ and
calls $\textsc{Search}(H,G,s,t,A)$ for each candidate template $A$.
We prove the following theorem in Sections~\ref{vtwo:structure-section}
and~\ref{vtwo:search-section}.

\newcommand{\fixedTemplateSearchStatement}{%
Suppose $s,t$ are connected and nonadjacent in the primal graph $G$ of $H$, and template $A$ has
$p\geq\kappa_{s,t}(G)$ rows. Every success of
$\textsc{Search}(H,G,s,t,A)$ returns a full realization of $A$ (Definition~\ref{def:template-realization}).
If any inclusion-wise minimal $s,t$-separator \hyperref[def:template-realization]{realizes} $A$, the call
succeeds. The call uses $2^{O(p^2\log(p+2))}\allowbreak N^2\log^2 N$ bit operations.%
}
\Needspace{6\baselineskip}
\begin{theorem}[Search for one template]\label{vtwo:search}
\fixedTemplateSearchStatement
\end{theorem}

By Theorem~\ref{vtwo:search}, if a minimal separator realizes $A$, then
\textsc{Search} succeeds. How do we ensure that the separator we return
is minimal? Among the successful calls, \textsc{MinCostSeparator}
minimizes $\gamma(A)$, breaking ties in favor of the fewest rows.

\begin{algorithm}[ht]
\caption{$\textsc{MinCostSeparator}(H,s,t,k)$}
\label{vtwo:outer}
\algrenewcommand\algorithmicrequire{\textbf{Input:}}
\algrenewcommand\algorithmicensure{\textbf{Output:}}
\begin{algorithmic}[1]
\Require A hypergraph $H$, distinct terminals $s,t\in\nodes(H)$, and an integer $k\geq0$.
\Ensure A minimal $s,t$-separator $S$ minimizing $\cost(S)$ among all $s,t$-separators of size at most $k$, and an optimal fractional cover of $S$. Return \emph{infeasible} if no $s,t$-separator meets the size bound.
\State Build the primal graph $G$ of $H$. If $s,t$ are disconnected, return $\varnothing$ with all weights zero.
\State If $s,t$ are adjacent, return infeasible. Cap $k$ at the number of nonterminals in hyperedges.
\State Compute $\kappa_0=\kappa_{s,t}(G)$ by flow, returning infeasible as soon as the flow exceeds $k$.
\For{each template $A\in \set{0,1}^{p\times q}$ with $\kappa_0\leq p\leq k$ and $1\leq q\leq p$}\label{vtwo:enumerate-templates}
  \State Compute $\gamma(A)$ and optimal column weights $x$ by~\eqref{vtwo:gamma}. \Comment{See also Lemma~\ref{vtwo:sparse}.}
  \State Call $\textsc{Search}(H,G,s,t,A)$. Among the returned \hyperref[def:template-realization]{realizations}, keep one with the smallest pair $(\gamma(A),p)$, comparing cost first. Store its maps $\alpha,\beta$ and the corresponding column weights $x$.
\EndFor
\State If all calls failed, return infeasible. Otherwise, using the retained maps and weights, return the image of $\alpha$ and the cover $y_e=\sum_{j:\beta(j)=e}x_j$ for each $e\in\Hedges(H)$.
\end{algorithmic}
\end{algorithm}

\begin{proof}[Correctness of Algorithm~\ref{vtwo:outer} for Theorem~\ref{thm:main}]
If the terminals are disconnected, the empty separator has cost zero. If
they are adjacent, no $s,t$-separator exists. Otherwise
every $s,t$-separator has size at least $\kappa_0=\kappa_{s,t}(G)$. Restricting $k$ to the
number of nonterminals in hyperedges preserves every minimal separator
by Section~\ref{vtwo:sec-model}. Each unit of flow requires a distinct
separator vertex (Appendix~\ref{app:structural}), justifying the early return.
Suppose a feasible separator exists. Let $\OPT$ be the minimum fractional-cover
cost under the size bound $k$, and let $K$ have the fewest vertices among
the feasible separators of cost $\OPT$. If $K'\subsetneq K$ separates $s,t$,
then $\rho^*_H(K')\leq \rho^*_H(K)$, contradicting our choice of $K$.
Hence $K$ is a minimal $s,t$-separator.
By Lemma~\ref{vtwo:sparse}, $K$ has an optimal cover using only
$q\le |K|\leq k$ hyperedges of positive weight. Take one row per vertex of $K$
and one column per such hyperedge in this optimal cover of $K$. As in Lemma~\ref{vtwo:reduction},
the resulting template $A_K$ has value $\gamma(A_K)=\OPT$. Since
$\kappa_0\le |K|\le k$ and $1\le q\le |K|$, line~\ref{vtwo:enumerate-templates}
tries the template $A_K$. By Theorem~\ref{vtwo:search}, the call to $\textsc{Search}(H,G,s,t,A_K)$ succeeds and returns a \hyperref[def:template-realization]{realization} of $A_K$. Thus
failure of every call certifies infeasibility.

Let $A$ be the template chosen by \textsc{MinCostSeparator} and $S$ the separator it returns.
The recovered weights cover $S$ at cost $\gamma(A)$, and the choice of
$A$ gives
\[
 \OPT\leq\cost(S)\leq\gamma(A)\leq\gamma(A_K)=\OPT .
\]
Thus both $S$ and its cover are optimal. Since we break ties in favor of
the fewest rows, $|S|\leq |K|$. By our choice of $K$, equality holds
and $S$ too is a minimal $s,t$-separator.
\end{proof}

How can \textsc{Search} find a realization of a $p$-row template
without testing all $\binom{|\nodes(H)|-2}{p}$ sets of nonterminals?
We use minimum $s,t$-separators to make these choices one piece at a time.

\section{Using minimum separators to organize the search}\label{vtwo:structure-section}

We use a chain of minimum separators due to Marx, O'Sullivan, and
Razgon~\cite{MOR} to divide the graph into pieces. The bags we define
here specify which vertices we consider together in \textsc{Search}.
We show how to use these bags both to test separation and to find
original hyperedges witnessing the columns of the template.

\subsection{Core, layers, and bags}\label{vtwo:core-layers-bags}
\textsc{Search} calls the recursive procedure \textsc{SearchTable} on a
graph $F$ with terminals $a,b$. The first call uses the primal graph
$F=G$ with $(a,b)=(s,t)$. Later calls
use the auxiliary graphs defined below. Here we assume that $a,b$ are
connected and nonadjacent in $F$. Let $n=|\nodes(F)|$, $m=|\edges(F)|$, and
$\kappa=\kappa_{a,b}(F)$. We count graph operations using \emph{adjacency lists},
one list of neighbors per vertex. In Sections~5--6 and Appendices~C--D,
$r$ denotes the number of sets in the following chain.

\newcommand{\separatorChainStatement}{%
There are $r\ge1$ sets $\{a\}\subseteq X_1\subsetneq\cdots\subsetneq X_r
\subseteq \nodes(F){\setminus}(\set{b}\cup N_F(\set{b}))$ such that
each $S_i=N_F(X_i)$ has size $\kappa=\kappa_{a,b}(F)$ and $\bigcup_{i=1}^r S_i$ contains
every minimum $a,b$-separator of $F$. The first set $X_1$ and the successive
differences (i.e., $X_i{\setminus}X_{i-1}$) can be found in $O(\kappa(n+m))$ time.%
}
\begin{lemma}[\cite{MOR}, Lemma 2.4]\label{vtwo:chain}
\separatorChainStatement
\end{lemma}

The construction is given in \hyperref[lem:mor-chain]{Appendix~\ref*{app:structural}}.
\begin{proposition}\label{vtwo:explicit-chain}
Each $S_i=N_F(X_i)$ is a minimum $a,b$-separator of $F$, $r\le n$, and all $X_i,S_i$ can
be listed in $O(\kappa(n+m)+n^2)$ graph operations.
\end{proposition}
\begin{proof}
Every $a,b$-path leaves $X_i$ through $S_i$. Neither terminal belongs to $S_i$, and
Lemma~\ref{vtwo:chain} gives $|S_i|=\kappa$. Strict nesting gives $r\le n$.
Maintain $X_i$ and its boundary, starting with two empty sets. Insert
the new vertices into $X_i$ and remove them from the boundary. Add to
the boundary their neighbors outside $X_i$. Every old boundary vertex
still outside $X_i$ retains a neighbor in $X_i$. Each adjacency list
is scanned at most once, and copying the sets takes $O(n^2)$ time in all.
\end{proof}

Let $S_0\eqdef\set{a}$ and $S_{r+1}\eqdef \set{b}$. We call
$Z\eqdef\bigcup_{i=0}^{r+1} S_i$ the \emph{core} of $F$. By
Lemma~\ref{vtwo:chain}, $Z$ contains every minimum $a,b$-separator.
A minimal $a,b$-separator may contain vertices outside $Z$.
To account for these vertices, let
$X_0\eqdef \varnothing$ and $X_{r+1}\eqdef \nodes(F){\setminus}\set{b}$. For $1\le i\le r+1$, the $i$th \emph{piece}
is the union of its \emph{layer} $L_i$ and its \emph{bag} $B_i$, where
\begin{equation}
	\label{eq:LiBi}
 L_i\eqdef X_i{\setminus}(X_{i-1}\cup S_{i-1}),\qquad
 B_i\eqdef S_{i-1}\cup S_i\cup\{a,b\}.
\end{equation}

\begin{figure}[H]
\centering
\begin{minipage}[c]{.50\linewidth}
\centering
\begin{tikzpicture}[
  vertex/.style={circle,draw,fill=white,minimum size=5.1mm,inner sep=0pt,font=\small},
  terminal/.style={vertex,rectangle,rounded corners=1pt},
  witness/.style={line width=1.25pt},
  x=.86cm,y=.85cm]
  \node[terminal] (s) at (-2.7,0) {$s$};
  \node[vertex,fill=black!18] (u) at (-.65,1.1) {$u$};
  \node[vertex,fill=black!18] (x) at (-.65,-1.1) {$x$};
  \node[vertex] (v) at (2.6,0) {$v$};
  \node[vertex] (w) at (-.1,-.4) {$w$};
  \node[terminal] (t) at (.43,.20) {$t$};
  \draw (s)--(u)--(t)--(v) (t)--(w) (s)--(x)--(v) (x)--(w);
  \draw[witness] (u)--(v)--(w)--(u);
\end{tikzpicture}
\end{minipage}\hfill
\begin{minipage}[c]{.47\linewidth}
\caption{Here the hyperedges of $H$ are the edges of $G$.
The shaded vertices $u,x$
form the boundary $S_1$ of $X_1=\set{s}$. Section~\ref{vtwo:table-example}
uses the three bold hyperedges as column witnesses.}
\Description{Six vertices, with terminals s and t boxed and boundary vertices u and x shaded.
The hyperedges are the edges of the graph. They form the triangle on u, v, w and the paths
s-u-t, s-x-v-t, and s-x-w-t. The three hyperedges of the triangle are bold.}
\label{fig:table-update-graph}
\end{minipage}
\end{figure}
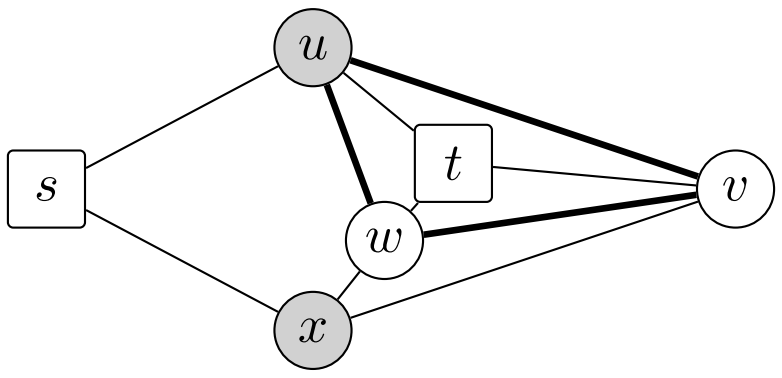

\emph{Running example.}
Consider Figure~\ref{fig:table-update-graph}. Every $s,t$-separator
contains $u$ since $s,u,t$ is a path. If it does not contain $x$, it
must contain both $v$ and $w$ to meet the paths $s,x,v,t$ and $s,x,w,t$.
Both $\{u,x\}$ and $\{u,v,w\}$ separate $s,t$. The unique minimum
separator $\{u,x\}$ costs two since no edge contains both vertices.
Allowing one more vertex reduces the cost to $3/2$ by the triangle
calculation in Section~\ref{vtwo:sec-templates}, since each edge meets
at most two vertices of $\{u,v,w\}$.

By Proposition~\ref{vtwo:explicit-chain}, each $S_i$ in the chain is
$\{u,x\}$. Each $X_i$ contains $s$ and excludes $x$, $t$ and the neighbors
of $t$. Hence $r=1$ and $X_1=\{s\}$. By~\eqref{eq:LiBi},
$B_1=B_2=Z=\{s,t,u,x\}$, $L_1=\varnothing$ and $L_2=\{v,w\}$.
Thus the cheaper separator uses both vertices outside the core.

\newcommand{\layerStructureStatement}{%
The layers $L_1,\dots,L_{r+1}$ are disjoint with union $\nodes(F){\setminus}Z$, and $N_F(L_i)\subseteq B_i$.
Every core vertex $v\in Z$ belongs to at least one bag. If $v$ belongs
to both $B_i$ and $B_j$ with $i<j$, then it belongs to every bag $B_d$ between them, where $i<d<j$.
Every edge $(u,v)\in \edges(F)$ where $u,v\in Z$ has both endpoints in some bag $B_i$.
Each bag has size at most $2\kappa+2$.%
}
\begin{lemma}\label{vtwo:bags}
\layerStructureStatement
\end{lemma}
\begin{proof}
Each vertex $v\notin Z$ lies in a unique difference $X_i{\setminus} X_{i-1}$. Since $v\notin S_{i-1}$, it belongs to $L_i$.
Let $S_j$ be the first boundary containing a nonterminal core vertex $v$, and let $X_i$ be the first set containing $v$.
For $j\le h<i$, $v$ lies outside $X_h$ and has a neighbor in $X_j\subseteq X_h$, so $v\in S_h$.
For $h\ge i$, $v\in X_h$, so $v\notin S_h$. Thus the bags containing $v$ are exactly $B_j,\ldots,B_i$.
Let $v\in L_i$ have a neighbor $w\notin L_i$. If $w\in X_i$, the definition of $L_i$ puts $w$ in $X_{i-1}\cup S_{i-1}$.
If $w$ were in $X_{i-1}$, its neighbor $v$ would belong to $S_{i-1}$, which $L_i$ excludes. Hence $w\in S_{i-1}$.
If $w\notin X_i$, then $w$ has a neighbor $v\in X_i$, so $w\in S_i$ (for $i=r+1$, the only such $w$ is $b$).
In both cases $w\in B_i$, proving $N_F(L_i)\subseteq B_i$. \hyperref[lem:structure]{Appendix~\ref*{app:structural}}
shows that no layer contains a core vertex, that each edge of $F[Z]$ lies in a bag, and that $|B_i|\le 2\kappa+2$.
\end{proof}

Let $P_i\eqdef \bigcup_{j=1}^i(B_j\cup L_j)$ for $1\le i\le r+1$. By Lemma~\ref{vtwo:bags},
$P_{r+1}=\nodes(F)$. For $1\le i\le r$, let $Q_i\eqdef \bigcup_{j=i+1}^{r+1}(B_j\cup L_j)$
be the union of the remaining pieces and $C_i\eqdef B_i\cap B_{i+1}$.
\begin{lemma}\label{vtwo:prefix}
$P_i\cap Q_i=P_i\cap(B_{i+1}\cup L_{i+1})=C_i$. No edge joins
$P_i{\setminus} C_i$ to $Q_i{\setminus} C_i$.
\end{lemma}
\begin{proof}
A layer vertex occurs in just one piece. A core vertex occurring in
both $P_i$ and $Q_i$ belongs to $B_i$ and $B_{i+1}$, since the bags
containing it are consecutive (Lemma~\ref{vtwo:bags}). Conversely, every
vertex of $C_i$ belongs to both pieces $i$ and $i+1$. This proves the
equalities. Every edge with both endpoints in the core lies in some bag,
and every edge incident to a layer vertex lies in the corresponding piece
by Lemma~\ref{vtwo:bags}. Thus both endpoints lie in $P_i$ or both lie in $Q_i$.
\end{proof}
Hence every path from $P_i{\setminus} C_i$ to $Q_i{\setminus} C_i$
meets $C_i$, which has at most $2\kappa+2$ vertices since $C_i\subseteq B_i$.

\subsection{Separation inside a layer}\label{vtwo:separation-inside-layer}
We use two labels, $\LL$ and $\RR$, to distinguish the two sides of a
separator. Vertices with the same label may lie in different components.
\begin{proposition}\label{vtwo:separation}
Let $S\subseteq \nodes(F){\setminus}\{a,b\}$. Then $S$ separates $a$ from $b$
if and only if $Z{\setminus} S$ admits a labeling by $\LL,\RR$, giving $a,b$
labels $\LL,\RR$ respectively, that satisfies both conditions below.
\begin{enumerate}[nosep]
\item The endpoints of each edge of $F[Z{\setminus} S]$ have the same label.
\item For each $i$, no connected component of $F[L_i{\setminus} S]$ has neighbors of
both labels in $B_i{\setminus} S$.
\end{enumerate}
\end{proposition}
\begin{proof}
If $S$ separates $a,b$, label each vertex of $Z{\setminus}S$ by $\LL$ if reachable from $a$ in $F\sminus S$, and $\RR$ otherwise.
Any two core vertices joined in $F\sminus S$ have the same label.
This applies both to adjacent vertices in (1) and to neighbors of the same component in (2).
Conversely, on any $a,b$-path avoiding $S$, some consecutive core vertices along the path have opposite labels because $a,b\in Z$.
If they are adjacent, they violate (1). Otherwise, the vertices between them on the path lie in the same
connected component of $F[L_j{\setminus}S]$ for some $j$, violating (2) since $N_F(L_j)\subseteq B_j$.
\end{proof}

\phantomsection\label{vtwo:auxiliary-construction}
Fix a template $A\in \set{0,1}^{p\times q}$. A \emph{bag assignment} $\phi:B_i\rightarrow [p]\cup \set{\LL,\RR}$ labels each
vertex of $B_i$ by $\LL,\RR$ or a row in $[p]$, with $\phi(a)=\LL$ and
$\phi(b)=\RR$. Each numerical label is used at most once and selects its
vertex for the $a,b$-separator. Suppose we have fixed $\phi$. Which vertices of $L_i$ do we need to
delete to satisfy condition~(2) of Proposition~\ref{vtwo:separation}?

We reduce this question to finding a separator in an \emph{auxiliary graph}
$F_{i,\phi}$. Add two new terminals $a_i,b_i$ to $F[L_i]$. Join $a_i$
to each vertex of $L_i$ with a neighbor labeled $\LL$ in $B_i$, and
$b_i$ to each vertex of $L_i$ with a neighbor labeled $\RR$ in $B_i$.
Let $T\subseteq L_i$. Observe that $F_{i,\phi}\sminus T$ contains an
$a_i,b_i$-path if and only if some component of $F[L_i{\setminus} T]$
has neighbors of both labels in $B_i$. Hence condition~(2) holds for
$L_i$ if and only if $T$ separates $a_i$ from $b_i$ in $F_{i,\phi}$.

To bound the depth of the recursion, we consider the \emph{excess}
$|K|-\kappa_{a,b}(F)$ of an $a,b$-separator $K$. If the excess is zero,
$K\subseteq Z$. We show that for a minimal separator $K$, the excess
decreases by at least one in each layer that $K$ meets.
\begin{lemma}\label{vtwo:excess}
Let $K$ be a minimal $a,b$-separator of $F$. Suppose $\phi:B_i\rightarrow [p]\cup \set{\LL,\RR}$ assigns distinct numerical values from $[p]$ to $K\cap B_i$ and labels each remaining bag vertex $\LL$ if reachable from
$a$ in $F\sminus K$, and $\RR$ otherwise. Then $K_i\eqdef K\cap L_i$ is a minimal
$a_i,b_i$-separator in $F_{i,\phi}$. If $K_i\ne\varnothing$, then
$$|K_i|-\kappa_{a_i,b_i}(F_{i,\phi})\le |K|-\kappa_{a,b}(F)-1.$$
\end{lemma}
\begin{proof}
Give each vertex $v\in Z{\setminus} K$ label $\LL$ if $a$ can reach $v$
in $F\sminus K$, and $\RR$ otherwise. These labels agree with $\phi$ on
$B_i{\setminus} K$ by hypothesis. The proof of
Proposition~\ref{vtwo:separation} shows that these labels satisfy its
conditions~(1) and~(2) with $S=K$.
By construction of the auxiliary graph, condition~(2) for $L_i$ means that
$K_i$ separates $a_i$ from $b_i$ in $F_{i,\phi}$.

Replace $K_i$ by any $a_i,b_i$-separator $T\subseteq L_i$ in $F_{i,\phi}$, and set $D\eqdef(K{\setminus}L_i)\cup T$.
Since $L_i\cap Z=\varnothing$, we retain the labels from $F\sminus K$ on $Z{\setminus}D=Z{\setminus}K$.
The surviving core edges still satisfy condition~(1) of Proposition~\ref{vtwo:separation}.
For $j\ne i$, the components in $L_j$ and their labeled bag neighbors are the same as for $K$, so condition~(2) holds there.
On $B_i{\setminus}D$, the labels agree with $\phi$. Since $T$ separates $a_i$ from $b_i$ in $F_{i,\phi}$,
no component of $F[L_i{\setminus}T]$ has bag neighbors of both labels. Thus condition~(2) holds in $L_i$ as well,
and Proposition~\ref{vtwo:separation} implies that $D$ separates $a$ from $b$ in $F$.
If $T\subsetneq K_i$, then $D\subsetneq K$, contradicting the minimality of $K$. Hence $K_i$ is minimal.

Suppose $K_i\ne\varnothing$. Since $K_i$ is minimal, its proper subset
$\varnothing$ cannot separate $a_i$ from $b_i$ in $F_{i,\phi}$.
Following Marx, O'Sullivan, and Razgon~\cite[proof of Claim~2.12]{MOR},
replace $K_i$ by a minimum $a_i,b_i$-separator $T$ in $F_{i,\phi}$ and
write $\kappa_i=|T|$. Then $T$ is nonempty, so
$D=(K{\setminus} L_i)\cup T$ contains a vertex of $L_i$. This vertex
lies outside the core $Z$ by Lemma~\ref{vtwo:bags}.
By Lemma~\ref{vtwo:chain}, every $a,b$-separator of $F$ of minimum
size $\kappa$ is contained in $Z$. Since $D$ separates $a$ from $b$
in $F$ and contains a vertex outside $Z$, $|D|\ge\kappa+1$. Replacing $K_i$ by $T$
saves exactly $|K_i|-\kappa_i$ vertices, giving
$|K_i|-\kappa_i=|K|-|D|\le |K|-\kappa-1$.
\end{proof}

\subsection{Finding column witnesses}
Let $U\eqdef\nodes(F){\setminus}\set{a,b}$ be the nonterminal vertices
of $F$. For each original hyperedge $e\in\Hedges(H)$, its \emph{trace}
on $U$ is $T_e\eqdef e\cap U$. The vertices of $T_e$ are pairwise
adjacent in the primal graph of $H$. We show that every set of pairwise
adjacent vertices in $F$ is contained in one of its pieces.
\begin{lemma}\label{vtwo:traces}
Let $Q\subseteq\nodes(F)$ be a clique, that is, a set of pairwise
adjacent vertices in $F$. If $Q$ intersects $L_i$, then $Q\subseteq L_i\cup B_i$
and $Q$ meets no other layer. If $Q$ meets no layer, then $Q$ is
contained in some bag.
\end{lemma}
\begin{proof}
Let $v\in Q\cap L_i$. Every vertex of $Q{\setminus}L_i$ is adjacent
to $v$ and hence belongs to $N_F(L_i)\subseteq B_i$ by
Lemma~\ref{vtwo:bags}. Thus $Q\subseteq L_i\cup B_i$. Since bags contain only core vertices and the
layers are disjoint, $Q$ intersects no other layer.

Now suppose $Q$ meets no layer, so $Q\subseteq Z$. The empty set lies in
every bag. For each $v\in Q$, the indices of the bags containing $v$ form
a nonempty interval by Lemma~\ref{vtwo:bags}. Any two distinct vertices
of $Q$ are adjacent and hence share a bag by the same lemma, so their
intervals intersect. If $Q\ne\varnothing$, let $h$ be the largest left
endpoint of these intervals. Every interval associated with a vertex of $Q$ starts at or before $h$ and
intersects an interval starting at $h$, so it contains $h$. Hence $Q\subseteq B_h$.
\end{proof}
Suppose $T_e$ is a clique in $F$. If $T_e$ meets $L_i$, we assign $e$
to $L_i$. By Lemma~\ref{vtwo:traces}, all vertices of $T_e$ outside
$L_i$ lie in $B_i$. Hence once we fix the assignment on $B_i$, only
the choices in $L_i$ remain to be made for this trace. If $T_e$ meets
no layer, we assign $e$ to the first bag containing $T_e$.

\section{Searching for a separator realizing a template}\label{vtwo:search-section}

Fix a $p\times q$ template $A$. We seek $p$ distinct vertices forming
an $s,t$-separator, one per row of $A$. For each column we must find
one hyperedge containing all the vertices assigned to its rows
(Definition~\ref{def:template-realization}). To find such a realization,
\textsc{Search} calls \textsc{SearchTable} (Algorithm~\ref{vtwo:search-table})
on $(G,s,t)$.

In a call on $(F,a,b)$, suppose we have processed the first $i-1$
pieces. The \emph{prefix table} $\mathcal T_{i-1}$ records our choices
on $P_{i-1}$, where $P_0=\{a,b\}$. For each assignment $\phi_i$ on
$B_i$, the \emph{layer table} $\mathcal Q_{i,\phi_i}$ records choices
of separators in $F_{i,\phi_i}$. We combine entries of the two tables
with $\phi_i$ to obtain $\mathcal T_i$. If a column requires vertices
of both $B_i$ and $L_i$, one hyperedge must contain them all.

\subsection{Computing the tables}\label{vtwo:search-computation}

\emph{The data of a call.}
A call $\textsc{SearchTable}(A,F,a,b,d,J,\mathcal R)$ selects vertices
from $U=\nodes(F){\setminus}\set{a,b}$. At the root, $(F,a,b)=(G,s,t)$.
A recursive call on a layer $L_i$ uses the auxiliary graph $F_{i,\phi_i}$.
The nonnegative integer $d$ bounds the excess of the separator.
The \emph{reserved rows} $J\subseteq[p]$ are those assigned to
vertices outside $U$ by the bag assignments in the ancestor calls.
For each original hyperedge $e$ passed to this call, $\mathcal R$ contains
exactly one record $(e,T_e,C_e)$. Its trace is $T_e=e\cap U$, and $C_e\subseteq J$
lists the rows whose previously assigned vertices belong to $e$.
For example, $\{u,v\}$ and $\{x,v\}$ in Figure~\ref{fig:table-update-graph}
have the same trace $\{v\}$ on $L_2$. If row~1 selects $u$, we
include it in $C_e$ for $\{u,v\}$ and omit it for $\{x,v\}$. We keep
both records.
Line~\ref{vtwo:enumerate-templates} of Algorithm~\ref{vtwo:outer} tries only templates with $p\ge\kappa_{s,t}(G)$.
At the root, \textsc{Search}
sets $d=p-\kappa_{s,t}(G)$ and $J=\varnothing$ and passes one record
$(e,e{\setminus}\set{s,t},\varnothing)$ for each hyperedge $e$ of $H$.

\begin{definition}[Witness for a column under a row map]\label{def:record-witness}
Let $\alpha:I\to U$ assign vertices to rows in $I\subseteq[p]{\setminus}J$.
A record $(e,T_e,C_e)\in\mathcal R$ \emph{witnesses column $j$ under $\alpha$}
if and only if
\[
 A_j\subseteq C_e\cup\{z\in I:\alpha(z)\in T_e\}.
\]
That is, $e$ contains the vertices assigned to all rows of $A_j$,
including those assigned in ancestor calls.
\end{definition}

When $a,b$ are disconnected, the sole entry uses no rows and labels
$a,b$ by $\LL,\RR$, respectively. A record can still witness column
$j$ if $A_j\subseteq C_e$
(line~\ref{vtwo:line-base-witness} of Algorithm~\ref{vtwo:search-table}).
For connected, nonadjacent terminals, the excess allowance $d$ and the available rows
bound the separator size by $h\eqdef\min\{\kappa_{a,b}(F)+d,p-|J|\}$.
Line~\ref{vtwo:line-row-bound} returns the empty table if even a minimum separator needs more than $p-|J|$ rows.

Each trace $T_e$ is a clique in $F$ because its vertices share the original hyperedge $e$,
and each auxiliary graph preserves all edges within its layer.
By Lemma~\ref{vtwo:traces}, line~\ref{vtwo:line-assign-records} assigns the record $(e,T_e,C_e)\in \mathcal R$
to the unique layer intersecting $T_e$, or to the first bag containing $T_e$ if it intersects no layer.

\subsubsection{What a prefix entry certifies}\label{vtwo:prefix-invariant}
By Lemma~\ref{vtwo:prefix}, the vertices common to the first $i$
pieces and the remaining pieces are precisely $C_i=B_i\cap B_{i+1}$
for $1\le i\le r$. Put $C_0=C_{r+1}=\{a,b\}$. We call the vertices
of $C_i$ the \emph{boundary vertices}. We \emph{index} $\mathcal T_i$
by triples $(I,W,\theta)$, where $I\subseteq[p]{\setminus}J$ is the set
of rows used in $P_i$ and $W\subseteq[q]$ the set of columns for which
we saved a witness. The map $\theta:C_i\to [p]\cup\set{\LL,\RR}$
assigns each selected boundary vertex its row and each remaining
one its side, with $\theta(a)=\LL$ and $\theta(b)=\RR$.

\begin{definition}[Prefix table entry]\label{def:prefix-entry}
At index $(I,W,\theta)$, an entry $(I,W,\theta,\alpha,\beta)$ of $\mathcal T_i$ stores a row map
$\alpha:I\to P_i{\setminus}\{a,b\}$ and a witness map $\beta:W\to\Hedges(H)$.
Write $S=\alpha(I)$ for the selected vertices. The entry $(I,W,\theta,\alpha,\beta)\in \mathcal T_i$ must satisfy four conditions.
\begin{enumerate}[nosep,label=\textup{(\arabic*)},ref=\arabic*]
\item\label{cond:prefix-rows} \emph{Row assignment.} The map $\alpha$ is injective (distinct rows select distinct vertices) and $|I|\le h$.
The vertices of $S\cap C_i$ are exactly those to which $\theta$ assigns a row in $[p]$,
and $\alpha(\theta(v))=v$ for each such vertex $v\in S\cap C_i$.
\item\label{cond:prefix-separation} \emph{Separation.} No path in $F[P_i]\sminus S$ joins a vertex of $C_i$ labeled $\LL$ to a vertex of $C_i$ labeled $\RR$. 
\item\label{cond:prefix-witness} \emph{Columns in $W$.} For each $j\in W$, the record for
$e=\beta(j)$ is assigned to one of the first $i$ pieces and
$A_j\subseteq C_e\cup\set{z\in I:\alpha(z)\in T_e}$.
Thus $e$ contains the vertex assigned to every row of $A_j$.
\item\label{cond:prefix-pending} \emph{Columns outside $W$.} For each $j\notin W$, every used row in $A_j$
is assigned to a vertex of $C_i$, that is, $A_j\cap I\subseteq\theta(C_i)\cap[p]$.
\end{enumerate}
\end{definition}
To see why we require condition~(\ref{cond:prefix-pending}), let
$z\in A_j\cap I$ and suppose $\alpha(z)=v\notin C_i$. Since $z\notin J$,
any record $(e,T_e,C_e)$ witnessing $j$ must have $v\in T_e$.
We assign the record to a piece containing $T_e$ (Lemma~\ref{vtwo:traces}).
But $v$ occurs in none of the remaining pieces (Lemma~\ref{vtwo:prefix}).
Hence we discard the entry unless $j\in W$.
At $C_{r+1}=\{a,b\}$ neither terminal is selected, so this applies
to every column using a row of $I$.

\Needspace{4\baselineskip}
\subsubsection{Extending a prefix by one piece}
\begin{definition}[Admissible bag labeling]\label{def:admissible-bag-labeling}
Let $\phi_i:B_i\to([p]{\setminus}J)\cup\{\LL,\RR\}$ label each vertex of $B_i$ by an
available row or a side (i.e., $\LL$ or $\RR$), and let $D_i=\phi_i^{-1}([p])$ be the vertices assigned rows.
The labeling $\phi_i$ is \emph{admissible} if all three conditions hold.
\begin{enumerate}[nosep,label=\textup{(\arabic*)},ref=\arabic*]
\item\label{cond:bag-rows} Distinct vertices of $D_i$ receive distinct rows.
\item\label{cond:bag-terminals} $\phi_i(a)=\LL$ and $\phi_i(b)=\RR$.
\item\label{cond:bag-edges} For every edge $(u,v)$ of $F[B_i]\sminus D_i$, it holds that $\phi_i(u)=\phi_i(v)$.
\end{enumerate}
\end{definition}

Let $R_i=\phi_i(D_i{\setminus}C_{i-1})$ be the rows assigned to
vertices that first appear in piece $i$. In line~\ref{vtwo:line-check-prefix}
we skip $\phi_i$ unless some entry of $\mathcal T_{i-1}$ agrees with
$\phi_i$ on $C_{i-1}$ and uses none of the rows in $R_i$.
For a record $(e,T_e,C_e)$ assigned to $B_i$, the rows assigned to
vertices of $e$ in ancestor calls are in $C_e$. Those assigned in
$B_i$ are $\phi_i(T_e\cap D_i)$. If their union contains $A_j$,
we include $j$ in $W_i^B$ and save one such $e$
(line~\ref{vtwo:line-piece-records}).

For a nonempty layer $L_i$, the selectable vertices of $F_{i,\phi_i}$ are exactly $L_i$.
Consider a record $(e,T_e,C_e)$ assigned to $L_i$.
By Lemma~\ref{vtwo:traces}, $T_e{\setminus}L_i\subseteq B_i$.
We reserve all rows used in $B_i$, but add to $C_e$ only the rows
assigned to vertices of $e$. That is,
\begin{equation}\label{vtwo:inherit}
 J_i=J\cup\phi_i(D_i),\qquad
 (e,T_e,C_e)\longmapsto (e,\,T_e\cap L_i,\,C_e\cup\phi_i(T_e\cap D_i)).
\end{equation}
Observe that $J_i$ need not include all the rows used in $P_{i-1}$.
Indeed, $T_e$ meets $P_{i-1}$ only in $C_{i-1}$ (Lemmas~\ref{vtwo:prefix}
and~\ref{vtwo:traces}), where the prefix entry must agree with $\phi_i$.
Hence $\phi_i$ determines which rows to add to $C_e$. We check for
repeated rows when combining the two entries.

If $d>0$, the child call (line~\ref{vtwo:line-layer-call}) uses $J_i$, the updated records $\mathcal R'_i$ from~\eqref{vtwo:inherit}, and
allowance $d-1$ to compute $\mathcal Q_{i,\phi_i}$.
If $d=0$, every separator within the allowance is minimum and lies in the core
(Lemma~\ref{vtwo:chain}). Thus no layer vertex can be selected. The empty selection
separates the auxiliary terminals exactly when they are disconnected, in which case
line~\ref{vtwo:line-layer-disconnected} tests the updated records for witnesses.
Thus we compute $\mathcal Q_{i,\phi_i}$ once for each admissible $\phi_i$
that passes the test in line~\ref{vtwo:line-check-prefix}.

Let $(I,W,\theta)$ index an entry of $\mathcal T_{i-1}$, and let
$I_i,W_i$ be the rows used and columns witnessed by an entry of
$\mathcal Q_{i,\phi_i}$. To combine these entries we require that
$\theta=\phi_i|_{C_{i-1}}$ and that $I,R_i,I_i$ be pairwise disjoint
(line~\ref{vtwo:line-combine}). The resulting index is
\begin{equation}\label{vtwo:transition}
 I'=I\cup R_i\cup I_i,\qquad W'=W\cup W_i^B\cup W_i,\qquad
 \theta'=\phi_i|_{C_i}.
\end{equation}
Line~\ref{vtwo:line-check-boundary} checks that $|I'|\le h$ and that, for each column $j\notin W'$,
every row in $A_j\cap I'$ labels a vertex of $C_i$ (condition~(\ref{cond:prefix-pending}) of Def.~\ref{def:prefix-entry}).
If both conditions hold and the index is new, we store the maps
$\alpha',\beta'$ in $\mathcal T_i$ (line~\ref{vtwo:line-store}).
We extend $\alpha$ by assigning the rows in $R_i$ and $I_i$ to the
selected bag and layer vertices, respectively. We keep $\beta(j)$ for
$j\in W$. For $j\in W'{\setminus}W$ we take the original hyperedge
saved for $j$ in the layer or the bag (Appendix~\ref{sec:transitions},
\eqref{eq:transition-alpha}--\eqref{eq:transition-beta}).

\begin{algorithm}[ht]
\caption{Computing $\textsc{SearchTable}(A,F,a,b,d,J,\mathcal R)$}
\label{vtwo:search-table}
\begin{algorithmic}[1]
\Require Template $A$, graph $F$, terminals $a,b$, excess bound $d$, reserved rows $J$, records $\mathcal R$.
\Ensure A table storing one separator and its row and witness maps per index. An entry using rows $I$ records a witness for every column $j$ with $A_j\cap I\ne\varnothing$.
\State If $a,b$ are adjacent, return the empty table.\label{vtwo:line-adjacent}
\If{$a,b$ are disconnected}
  \State For each $j$ with $A_j\subseteq C_e$ for some $(e,T_e,C_e)\in\mathcal R$, save one such $e$.\label{vtwo:line-base-witness}
  \State \Return a table with one entry, $I=\varnothing$, $\theta(a)=\LL$, $\theta(b)=\RR$ and the saved witnesses.\label{vtwo:line-disconnected}
\EndIf
\State Compute $\kappa=\kappa_{a,b}(F)$ by flow, returning the empty table once the flow exceeds $p-|J|$.\label{vtwo:line-row-bound}
\State Set $h=\min\{\kappa+d,p-|J|\}$ and construct the pieces $L_i\cup B_i$.
\State Assign each $(e,T_e,C_e)\in\mathcal R$ to the layer meeting $T_e$, if one exists, and otherwise to the first bag containing $T_e$.\label{vtwo:line-assign-records} \Comment{Lemma~\ref{vtwo:traces}}
\State Initialize $\mathcal T_0$ with one entry indexed by $(\varnothing,\varnothing,\theta_0)$ and with empty maps $\alpha,\beta$. On $C_0=\{a,b\}$, set $\theta_0(a)=\LL$ and $\theta_0(b)=\RR$.
\For{$i=1,\ldots,r+1$}\label{vtwo:line-piece-loop}
  \State Set $\mathcal T_i\gets\varnothing$.
  \For{each admissible bag labeling $\phi_i$ of $B_i$ (Definition~\ref{def:admissible-bag-labeling})}
    \State Set $D_i\gets\phi_i^{-1}([p])$ and $R_i\gets\phi_i(D_i{\setminus}C_{i-1})$.
    \State Skip $\phi_i$ unless an index $(I,W,\theta)$ of $\mathcal T_{i-1}$ satisfies $\theta=\phi_i|_{C_{i-1}}$ and $I\cap R_i=\varnothing$.\label{vtwo:line-check-prefix}
    \State {\hypersetup{localanchorname}\phantomsection\label{vtwo:line-piece-records}}Let $W_i^B$ consist of the columns $j$ with $A_j\subseteq C_e\cup\phi_i(T_e\cap D_i)$ for some record $(e,T_e,C_e)\in \mathcal R$ assigned to $B_i$. Save one such $e$ per column.
    \If{$L_i=\varnothing$}\label{vtwo:line-layer-test}
      \State Give $\mathcal Q_{i,\phi_i}$ one entry indexed by $(\varnothing,\varnothing,\theta_i^L)$ with empty maps, where $\theta_i^L(a_i)=\LL$ and $\theta_i^L(b_i)=\RR$.
    \Else
      \State Construct $F_{i,\phi_i}$. Form $J_i,\mathcal R'_i$ by~\eqref{vtwo:inherit} from $\phi_i$ and the records assigned to $L_i$. \label{vtwo:line-layer-prepare}
      \If{$d>0$}
        \State $\mathcal Q_{i,\phi_i}\gets\textsc{SearchTable}(A,F_{i,\phi_i},a_i,b_i,d-1,J_i,\mathcal R'_i)$.\label{vtwo:line-layer-call}
      \ElsIf{$a_i,b_i$ are disconnected in $F_{i,\phi_i}$}
        \State Form $\mathcal Q_{i,\phi_i}$ as in lines~\ref{vtwo:line-base-witness}--\ref{vtwo:line-disconnected} using $\mathcal R'_i$ and terminals $a_i,b_i$.\label{vtwo:line-layer-disconnected}
      \Else
        \State $\mathcal Q_{i,\phi_i}\gets\varnothing$.\label{vtwo:line-layer-connected}
      \EndIf
    \EndIf
    \For{each index $(I,W,\theta)$ of $\mathcal T_{i-1}$ and each entry of $\mathcal Q_{i,\phi_i}$ with rows $I_i$ and columns $W_i$}\label{vtwo:line-prefix-loop}
      \State {\hypersetup{localanchorname}\phantomsection\label{vtwo:line-combine}}Require $\theta=\phi_i|_{C_{i-1}}$ and $I,R_i,I_i$ pairwise disjoint. Form $(I',W',\theta')$ by~\eqref{vtwo:transition}.
      \State {\hypersetup{localanchorname}\phantomsection\label{vtwo:line-check-boundary}}Require $|I'|\le h$ and $A_j\cap I'\subseteq\theta'(C_i)\cap[p]$ for every $j\notin W'$.
      \State {\hypersetup{localanchorname}\phantomsection\label{vtwo:line-store}}If $\mathcal T_i$ has no entry with index $(I',W',\theta')$, insert an entry $(I',W',\theta', \alpha',\beta')$ where $\alpha'$ and $\beta'$ are the row and witness maps.
    \EndFor
  \EndFor
\EndFor
\State \Return $\mathcal T_{r+1}$\label{vtwo:line-return-final}
\end{algorithmic}
\end{algorithm}

At the root, \textsc{Search} returns the maps for the index with $I=[p]$, $W=[q]$,
$\theta(s)=\LL$, and $\theta(t)=\RR$, or reports failure if this index is absent.

\subsubsection{A worked example of a table update}\label{vtwo:table-example}
Consider the graph in Figure~\ref{fig:table-update-graph} and the
template in~\eqref{vtwo:triangle-template}. Assign rows $1,2,3$ to
$u,v,w$, respectively. In both bags $B_1=B_2=\set{s,t,u,x}$, label
$s,x$ by $\LL$ and $t$ by $\RR$. Since $L_1=\varnothing$, only row~1
is used in the first piece. Each column requires two rows, so
$I=\{1\}$ and $W=\varnothing$. Can we keep this entry even though
neither column~1 nor column~2 has a witness? Both columns use row~1,
and the vertex assigned to this row, $u$, also occurs in the next bag.
Thus $u\in C_1=B_1\cap B_2$, condition~(\ref{cond:prefix-pending})
holds and we keep the entry in $\mathcal T_1$.

Here $p=3$ and $\kappa=2$, so $d=1$. The child for $L_2=\set{v,w}$
reserves row~1 and has allowance zero. Both $v,w$ are adjacent to
$x,t$ of opposite labels, hence to both auxiliary terminals. Thus
$\{v,w\}$ is the unique minimum separator in the child.

In the call on $F_{2,\phi_2}$ the hyperedges $\set{u,v}$ and $\set{x,v}$
have the same trace $\set{v}$. Since $u$ has row~1 and $x$ has
label $\LL$, only the record for $\set{u,v}$ inherits row~1
by~\eqref{vtwo:inherit}. Thus, assigning row~2 to $v$ gives a
witness for column~1, namely $\set{u,v}$. The edges $\set{u,w}$ and $\set{v,w}$ witness
columns~2 and~3, respectively. This gives an entry in
$\mathcal Q_{2,\phi_2}$ with $I_2=\{2,3\}$ and $W_2=[3]$.
Since $B_2$ adds no new row, combining this entry with the prefix entry
gives $I'=W'=[3]$ in $\mathcal T_2$ by~\eqref{vtwo:transition}, with
$\theta'(s)=\LL$ and $\theta'(t)=\RR$. The three bold edges with weight $1/2$ each cover $\{u,v,w\}$ at cost
$3/2$. The table may keep a different realization at this index.

\subsection{Correctness of the fixed-template search}\label{vtwo:search-correctness}

\newcommand{\recursiveSearchGuarantees}[1]{%
Consider a call to \textsc{SearchTable} with nonadjacent terminals $a,b$
and $h=\min\{\kappa_{a,b}(F)+d,p-|J|\}$. We induct on $d$ and, within a
call, on the number of pieces processed.

\begin{itemize}[nosep]
\item \emph{Soundness.} In every returned entry $(I,W,\theta,\alpha,\beta)$, the row map
$\alpha:I\to\nodes(F){\setminus}\{a,b\}$ is injective,
$I\subseteq[p]{\setminus}J$, and $\alpha(I)$ is an $a,b$-separator of size at most $h$.
For each $j\in W$, the record for $\beta(j)$ witnesses $j$ under $\alpha$
(Def.~\ref{def:record-witness}). Every column using a row of $I$ belongs to $W$.
\item #1\emph{Completeness.}
Fix an inclusion-wise minimal $a,b$-separator $K$ of size at most $h$ and a bijection
$\alpha_K:I_K\to K$, where $I_K\subseteq[p]{\setminus}J$. Suppose every column $j\in[q]$
with $A_j\cap I_K\ne\varnothing$ has a witness under $\alpha_K$ in $\mathcal R$.
Then the returned table contains an entry with index $(I_K,W,\theta)$, where
$\theta(a)=\LL$, $\theta(b)=\RR$, and $W$ contains every column witnessed under
$\alpha_K$ in $\mathcal R$.
\end{itemize}%
}
\recursiveSearchGuarantees{\phantomsection\label{vtwo:call-completeness}}

For soundness, give each surviving prefix component the common label
of its surviving boundary vertices. Similarly, give each surviving
layer component the common label of its neighbors in $B_i{\setminus}D_i$.
Indeed, neighbors of both labels would give a path between the
auxiliary terminals. If a component has no prescribed label, we may
give it either label. The labels agree on the surviving vertices of $C_{i-1}$.
No edge joins the two parts outside $C_{i-1}$ (Lemma~\ref{vtwo:prefix}),
and each surviving bag edge joins equally labeled vertices.
Any path joining opposite sides would therefore have
an edge whose endpoints have different labels, a contradiction.
Since the new rows in $R_i$ and $I_i$ select distinct new vertices,
$\alpha'$ extends $\alpha$ injectively. By~\eqref{vtwo:inherit}, each
layer witness contains the required bag vertices as well. Finally, neither vertex of $C_{r+1}=\{a,b\}$
has a row, so $j\in W$ whenever $A_j\cap I\ne\varnothing$
(Definition~\ref{def:prefix-entry}(\ref{cond:prefix-pending})).

For completeness, let $\phi_i$ assign each $v\in K\cap B_i$ its row
$\alpha_K^{-1}(v)$ and label the other bag vertices by $\LL$ if
reachable from $a$ in $F\sminus K$ and by $\RR$ otherwise. By Lemma~\ref{vtwo:excess},
$K_i=K\cap L_i$ is a minimal separator in $F_{i,\phi_i}$ and, if
nonempty, has excess at most $d-1$. Put $I_i=\alpha_K^{-1}(K_i)$.
Let $z\in A_j\cap I_i$. Any record $(e,T_e,C_e)$ witnessing $j$
under $\alpha_K$ has $\alpha_K(z)\in T_e\cap L_i$, so we assign it to $L_i$.
It still witnesses $j$ in the child since~\eqref{vtwo:inherit} adds
the rows of the selected bag vertices in $T_e$ to $C_e$.

If $K_i\ne\varnothing$, its rows avoid $J_i$. By the induction hypothesis at $d-1$,
$\mathcal Q_{i,\phi_i}$ has an entry using exactly $I_i$ and witnessing
every column witnessed under $\alpha_K$ by a record assigned to $L_i$.
If $K_i=\varnothing$, the layer is empty or its terminals are disconnected,
giving the same conclusion.

By induction on $i$, $\mathcal T_i$ has an entry with rows
$\alpha_K^{-1}(K\cap P_i)$, labels $\phi_i|_{C_i}$ and at least
the columns witnessed under $\alpha_K$ in the first $i$ pieces.
Indeed, the bag labels agree on $C_{i-1}$ and the new rows are unused
since $\alpha_K$ is injective. To verify line~\ref{vtwo:line-check-boundary},
let $j\notin W'$ and $z\in A_j\cap I'$. A record witnessing $j$ under
$\alpha_K$ must belong to a later piece, since otherwise $j\in W'$. Thus $\alpha_K(z)$ occurs
both in $P_i$ and in that piece, so $\alpha_K(z)\in C_i$
(Lemma~\ref{vtwo:prefix}).

It remains to show why one pair of maps $(\alpha,\beta)$ per index
suffices. For fixed $\phi_i$, the prefix and layer indices determine
whether we can combine the two entries and, if so, the resulting index (lines~\ref{vtwo:line-combine}--\ref{vtwo:line-check-boundary}).
Any later trace meets $P_i$ only in $C_i$, where $\theta'$ fixes
the selected vertices and their rows. Witnessing additional columns
only reduces the number tested in line~\ref{vtwo:line-check-boundary}.
Thus we can use the stored maps even if they give a different separator.

At the root, $J=\varnothing$ and $d=p-\kappa_{s,t}(G)$, so $h=p$.
Each original hyperedge has a record with $C_e=\varnothing$. Let $\theta_0(s)=\LL$ and $\theta_0(t)=\RR$.
By soundness, the maps at $([p],[q],\theta_0)$ select an $s,t$-separator
and satisfy $\alpha(A_j)\subseteq\beta(j)$ for every $j$, giving a full
realization of $A$ (Definition~\ref{def:template-realization}). Conversely, a minimal separator realizing $A$ uses all rows and
witnesses all columns, so completeness guarantees an entry in
$\mathcal T_{r+1}$ with index $([p],[q],\theta_0)$.

Appendix~\ref{app:search-proofs} gives the full correctness proof for
Theorem~\ref{vtwo:search} (Lemmas~\ref{lem:search-soundness} and~\ref{lem:search-completeness}).

\subsection{Size of the recursion tree and total running time}\label{vtwo:runtime}

Each recursive call decreases the allowance $d$ by one. Hence the
depth of the recursion tree is at most $p-\kappa_{s,t}(G)$. To bound
the number of calls at each depth, we count how many of them contain
a given vertex.

\begin{lemma}[Size of the recursion tree]\label{vtwo:tree}
Let $n=|\nodes(H)|$ and $X\eqdef(p+2)^{2p+2}$. Consider the tree $T$ of
recursive calls starting at a call with allowance $d$. If $F_u$ denotes
the graph in call $u$, then
\[
 |\nodes(T)|\le 1+n\sum_{z=1}^d X^z\le(d+1)nX^d,
 \qquad
 \sum_{u\in\nodes(T)}|\nodes(F_u)|\le 3(d+1)nX^d.
\]
\end{lemma}
\begin{proof}
Fix $v\in\nodes(H)$. A child call on $L_i$ contains $v$ as a
nonterminal if and only if $v\in L_i$. By Lemma~\ref{vtwo:bags},
at most one layer of the parent contains $v$, in which case $v$
is also a nonterminal in the parent.
Since $\kappa_{a,b}(F)\le p-|J|$ in a call that recurses
(line~\ref{vtwo:line-row-bound}), Lemma~\ref{vtwo:bags} gives $|B_i|\le2p+2$.
Each vertex has at most $p+2$ labels. Line~\ref{vtwo:line-layer-call}
makes at most one call per labeling of $B_i$, so at most $X$ children
have $v$ as a nonterminal. There is one root. If $v$ is a nonterminal
in at most $X^z$ calls at depth $z$, it is a nonterminal in at most
$X\cdot X^z=X^{z+1}$ calls at depth $z+1$.

Let $U_u$ be the set of nonterminal vertices of $F_u$.
At depth $z$, each of the $n$ vertices belongs to at most $X^z$ sets
$U_u$, so $\sum_{u\text{ at depth }z}|U_u|\le nX^z$. Each nonroot call
comes from a nonempty layer, so $|U_u|\ge1$ and
$|\nodes(F_u)|=|U_u|+2\le3|U_u|$. Thus depth $z\ge1$ has at most
$nX^z$ calls and $3nX^z$ vertices in total. Sum over $z=1,\ldots,d$
and add the root with at most $n+2\le3n$ vertices.
\end{proof}

\newcommand{\workPerCallStatement}{%
For a template with $p$ rows, a call $u$ of \textsc{SearchTable} on a graph with
$n_u=|\nodes(F_u)|$ vertices uses $2^{O(p\log(p+2))}n_uN\log^2 N$ bit operations,
excluding its recursive calls.%
}
\begin{lemma}[Work per call]\label{vtwo:work-per-call}
\workPerCallStatement
\end{lemma}
We stop as soon as the flow exceeds $p-|J|$. Hence at most $p+1$
path searches suffice. We spend $O((p+1)n_u^2)$ operations computing
the flow and, if $\kappa\le p-|J|$, listing the chain and its boundaries
(Proposition~\ref{vtwo:explicit-chain}). Since $n_u\le n+2$, we have $n_u^2=O(n_uN)$.

There are at most $n_u$ pieces by strict nesting in Lemma~\ref{vtwo:chain},
and at most $X$ assignments per bag.
The prefix table has at most $2^{p+q}X$ entries, and the layer table
at most $2^{p+q}$ since its terminal labels are fixed.
Thus we try $2^{O(p\log(p+2))}$ combinations per piece.
For each bag assignment we can scan all the records in $p^{O(1)}N$
operations. To construct $F_{i,\phi_i}$, it suffices to test each
vertex of $L_i$ for adjacency to the vertices of $L_i\cup B_i$.
Since the layers are disjoint, we inspect at most
$\sum_i |L_i|n_u\le n_u^2$ pairs for one assignment per bag, and
at most $Xn_u^2$ over all assignments. \hyperref[proof:work-per-call]{Appendix~\ref*{sec:search-runtime}}
gives the details and accounts for the bit costs.

By Lemma~\ref{vtwo:tree}, $\sum_u n_u\le 3(d+1)nX^d$. Since $d\le p$ and $n\le N$,
summing Lemma~\ref{vtwo:work-per-call} over all calls gives
$2^{O(p^2\log(p+2))}N^2\log^2 N$ bit operations for one template
(Theorem~\ref{vtwo:search}).

For each of at most $2^{O(k^2)}$ templates, we test $p!(p!+1)^q$
weight assignments (Lemma~\ref{vtwo:sparse}) and run one search.
Each test takes $p^{O(1)}$ bit operations on $O(p\log(p+2))$-bit integers.
Since $q\le p\le k$, the total including preprocessing and cover recovery is
$2^{O(k^2\log(k+2))}N^2\log^2 N$ bit operations
(Theorem~\ref{thm:main}, Appendix~\ref{app:templates}).

\bibliographystyle{ACM-Reference-Format}
\bibliography{references}
\clearpage
\appendix
\raggedbottom
\counterwithin{theorem}{section}
\counterwithin{equation}{section}
\counterwithin{algorithm}{section}
\section{Separators and query plans}\label{app:preliminaries}

\begin{proposition}[Separators in a hypergraph and its primal graph]\label{prop:primal-separators}
Let $G$ be the primal graph of $H$ and let $D\subseteq\nodes(H)$. The primal graph of
$H\sminus D$ is $G\sminus D$. Two surviving vertices are joined by a walk in $H\sminus D$ exactly when a path joins them in $G\sminus D$.
Hence, for any distinct terminals $s,t$ and integer $k\ge0$, $H$ and $G$ have the same $s,t$-separators and the same minimal $s,t$-separators of size at most $k$.
\end{proposition}
\begin{proof}
Both graphs have vertex set $\nodes(H){\setminus}D$. Two distinct surviving vertices belong
to a common $e{\setminus}D$ exactly when they belong to the same original hyperedge $e$.
Thus the two graphs have the same edges. A walk in the hypergraph gives a walk in the graph, from which we obtain
a path by removing repetitions. Conversely, choosing a surviving hyperedge for each edge of a graph path
gives a hypergraph walk with the same endpoints. We apply this equivalence with $D=S$ to test separation,
and with $D$ ranging over the proper subsets of $S$ to test minimality. The cardinality bound is the same in both graphs.
\end{proof}

\paragraph{Size of the table on a separator.}\label{app:message-size}
Fix a join query with $m\ge1$ atoms, a tree decomposition of its hypergraph
$H$ and input relations of at most $M$ tuples each. \messageSizeStatement.
\begin{proof}
The bottom-up pass is the same for a Boolean query and a query returning
all variables. Each bag joins the projections of all atoms onto its variables
with the tables received from its children, then projects the result onto
the variables $S$ shared with its parent~\cite[Theorem~4.3 and Eq.~(6)]{DeedsEtAlPODS26}.
These tuples belong to the join of the atoms projected onto $S$, so the AGM
bound gives at most $M^{\cost(S)}$ tuples~\cite{AtseriasGM13}.

For the lower bound, assume $M\ge m$. Linear programming duality gives weights
$x_v\ge0$ on $S$ with $\sum_{v\in S}x_v=\cost(S)$ and
$\sum_{v\in e\cap S}x_v\le1$ for every atom $e$.
We assign each $v\in S$ a domain of size $\lfloor(M/m)^{x_v}\rfloor$ and
every other variable a singleton domain. For each atom, we insert all tuples induced
by these domains into the corresponding relation. Each atom contributes at most
$M/m$ tuples, so even a relation used more than once has at most $M$ tuples.
Observe that every assignment to $S$ from these domains extends to a solution and therefore
appears in the table. This gives at least $\prod_{v\in S}\lfloor(M/m)^{x_v}\rfloor
=\Omega(M^{\cost(S)})$ distinct tuples as $M$ grows.
\end{proof}

\paragraph{Allowing one more shared variable.}\label{app:binary-family}
Let $A,B$ be disjoint sets of $m$ and $m+1$ variables, respectively,
where $m\ge2$. Take two more variables $s,t$. Join $s$ to every vertex
of $A$, every vertex of $A$ to every vertex of $B$, and every vertex of
$B$ to $t$. Also join every two vertices of $B$. Each edge is a distinct
binary atom.

Both $A$ and $B$ separate $s$ from $t$. Since each atom meets $A$ in at
most one vertex, the $m$ atoms at $s$ give an optimal cover of $A$.
On the other hand, $\cost(B)=(m+1)/2$. Each atom covers at most two
vertices and assigning weight $1/m$ to each pair in $B$ attains this bound.

Consider the two decompositions with bags
$\{s\}\cup A,\, A\cup B\cup\{t\}$ and
$\{s\}\cup A\cup B,\, B\cup\{t\}$, respectively.
Both have fractional width $m+1$. Each larger bag has $2m+2$ variables
and can be covered by $m+1$ disjoint pairs. In the first, match $A$ to
$m$ members of $B$ and the remaining member to $t$. In the second,
match $s$ to one member of $A$, the remaining $m-1$ members to distinct
members of $B$, and the last two members of $B$ to each other. The atoms
at $s$ or $t$ cover the respective smaller bag.

Could we do better with more bags? In any decomposition of fractional
width at most $m+1$, contract each edge for which one bag is contained
in the other, keeping the larger bag. The other intersections are
unchanged. Indeed, if $B_u\subseteq B_v$ and $z$ is another neighbor
of $u$, then $B_z\cap B_v=B_z\cap B_u$ by connectedness. At least two
bags remain since covering all $2m+3$ variables costs at least $(2m+3)/2$.

Each remaining intersection is a separator since each incident bag has
a variable absent from the other. Every separator contains $A$ or $B$,
since if a vertex of each survives, all surviving vertices are connected
through them. Hence if adjacent bags share at most $m$ variables, each
remaining intersection contains $A$ and costs at least $m$. Even without
this restriction it costs at least $(m+1)/2$. The two decompositions
attain these bounds.

\begin{proofresult}[Hardness]{Proposition}{prop:uncapped-hardness}{app:separator-hardness}
\hardnessStatement
\end{proofresult}
\begin{proof}
In both reductions, we set $k=|\nodes(H)|-2$, where $H$ is
the resulting hypergraph. Since every separator leaves at least
two vertices outside it, this bound admits every separator of $H$.

Samer and Szeider~\cite[Definition~3 and Theorem~3]{SamerSzeider} prove that it is NP-hard to decide
whether at most $b$ edges of a graph $G$ cover an $s,t$-separator, meaning that
the separator may be any subset of the union of the chosen edges. We keep
their graph, terminals and integer budget, taking each edge of $G$ as one hyperedge
of $H$. We show that on the graphs in their reduction, allowing fractional weights
gives exactly the same cost for every set of nonterminals.

In their construction~\cite[Fig.~4 and the accompanying edge list]{SamerSzeider},
$G\sminus\{s,t\}$ is \emph{bipartite}. One side of the bipartition contains the literal vertices
(variables and their negations) and $s_C,t_C$ for each clause $C$.
The other contains variable centers and occurrence vertices.
Each remaining edge joins a literal to its center or to an occurrence,
or an occurrence to a clause vertex.
Every nonterminal is incident to an original edge.

For $S\subseteq\nodes(G)\setminus\{s,t\}$, take a largest \emph{matching}
in $G[S]$, that is, $h$ pairwise disjoint edges covering $2h$ vertices.
Adding one incident edge of $G$ for each remaining
vertex covers $S$ with at most $h+(|S|-2h)=|S|-h$ edges. Conversely, by
K\H{o}nig's theorem, $h$ vertices meet every edge of the bipartite graph $G[S]$.
Every original edge therefore meets the remaining $|S|-h$ vertices at most once.
Summing the fractional covering inequalities for these vertices, we get a
lower bound of $|S|-h$ on the total weight. The integral cover above attains
this bound by assigning weight one to each chosen edge.

Thus an $s,t$-separator of fractional cost at most $b$ exists exactly when the
original instance admits a separator covered by at most $b$ edges.

For the case without specified terminals, use the graphs of Samer and
Szeider~\cite[Theorem~4]{SamerSzeider}. Their construction replaces each
of the two terminals by $b+1$ pairwise nonadjacent copies with identical
neighbors. Let $D$ be a separator of fractional cost at most $b$ in such
a graph. Each edge meets at most one copy of each terminal, so covering
all $b+1$ copies of either terminal would cost at least $b+1$. Thus at
least one copy of each terminal survives. We restore the deleted copies one
at a time. Every surviving neighbor of a restored copy is already adjacent
to a surviving copy of the same terminal, so the restoration cannot join
two previously distinct components. Hence the set $X\subseteq D$
of vertices that remain deleted is still a separator of fractional cost at
most $b$. Once all terminal copies are excluded, the remaining vertices
induce the same bipartite graph as in the first reduction. Applying the
matching argument above to $X$ gives an integral cover of $X$ by at most
$b$ edges. Conversely, an integral cover of any separator is a fractional
cover of the same cost. This proves hardness for the global case.

Both problems belong to NP. Given $S$, we check that $|S|\le k$
and that its removal separates the specified terminals or leaves
at least two nonempty components, respectively. We then verify
by linear programming that $\rho_H^*(S)\le b$.
All these checks take polynomial time.
\end{proof}

\section{The optimizer and its bit complexity}\label{app:templates}\label{app:optimizer-runtime}

\begin{proofresult}[Minimum fractional-cover separator]{Theorem}{thm:main}{proof:main-separator}
\mainSeparatorStatement
\end{proofresult}
\begin{proof}
In Section~\ref{vtwo:sec-outer} we showed that Algorithm~\ref{vtwo:outer}
returns a minimal separator of minimum cost and an optimal cover, or
correctly reports infeasibility. It remains to bound the number of bit operations.

\emph{Preparing the graph.}
We number the vertices and hyperedges consecutively, retaining their original
identifiers. Even a linear search per incidence takes $O(N^2)$ operations in all.
We mark adjacent pairs in a zero--one matrix indexed by the vertices
of $G$. When we first mark a pair, we add it to the adjacency lists.
Initializing the matrix and scanning the pairs in each hyperedge takes
$O(|\nodes(H)|^2+N+\sum_{e\in\Hedges(H)}|e|^2)=O(N^2)$ graph operations.
Within this bound we test whether the terminals are connected and
whether they are adjacent. We also count the nonterminals belonging to a hyperedge.
Reading and capping the binary integer $k$ takes
$O((\log(k+2)+\log N)^2)$ bit operations.

For connected, nonadjacent terminals we use the flow computation of
\hyperref[lem:mor-chain]{Appendix~\ref*{app:structural}}.
Every augmentation increases the flow by at least one, and the flow value
is a lower bound on $\kappa_{s,t}(G)$. We can therefore report infeasibility
as soon as the value exceeds the capped $k$. Otherwise the first unsuccessful
path search gives the exact value $\kappa_0$. In either case at most $k+1$
path searches suffice, each taking $O(N^2)$ graph operations.
Indices, capacities and flow values use $O(\log N)$ bits, so preprocessing
takes $O((k+1)N^2\log^2 N)$ bit operations.

\emph{Computing the template value.}
For a $p\times q$ template $A$, Lemma~\ref{vtwo:sparse} applied to its rows
and columns gives optimal weights $n_j/D$ with $1\le D\le p!$ and
$0\le n_j\le p!$. We try every such tuple $(D,n_1,\dots,n_q)$. It is feasible
exactly when $\sum_{j:A_{ij}=1}n_j\ge D$ for each row $i$.
We compare feasible totals $(\sum_j n_j)/D$ by cross multiplication.
The numerators are at most $p\,p!$ and the products at most $p(p!)^2$, so
each tuple takes $p^{O(1)}$ bit operations to check. Since $q\le p$, trying
all $p!(p!+1)^q=2^{O(p^2\log(p+2))}$ tuples gives $\gamma(A)$ and
an optimal weight vector within this bit bound.

\emph{Searching and recovering the cover.}
Theorem~\ref{vtwo:search} gives $2^{O(p^2\log(p+2))}\allowbreak N^2\log^2 N$
bit operations per search. For all templates, the
denominators are at most $k!$ and the total numerators at most $k\,k!$.
We compare $(\gamma(A),p)$ with the best pair found so far and keep the maps
and weights if the new pair is better. This takes $k^{O(1)}\log^2 N$ bit operations.
For the template chosen by the algorithm, we initialize the numerator of each original
hyperedge to zero. For each column $j$, we add $n_j$ to the numerator of its witness
$\beta(j)$, keeping the common denominator $D$. This recovers the separator's
cover even when several columns use the same hyperedge. Writing the
separator and this cover takes $k^{O(1)}N\log^2 N$ bit operations.

Section~\ref{vtwo:sec-templates} bounds the number of candidate matrices
by $2^{O(k^2)}$. Each can be generated and checked for empty rows or
columns in $k^{O(1)}$ bit operations. Since $p\le k$, the total, including
preprocessing and output, is $2^{O(k^2\log(k+2))}N^2\log^2 N$.
\end{proof}

\begin{proofresult}[Unspecified terminals]{Corollary}{cor:unspecified-terminals}{proof:unspecified-terminals}
\unspecifiedTerminalsStatement
\end{proofresult}
\begin{proof}
Let $n=|\nodes(H)|$. If $n<2$, no deletion leaves two nonempty components.
Otherwise we choose $\min\{k+1,n\}$ vertices as roots. We apply
Theorem~\ref{thm:main} to each pair consisting of a root and another
vertex. Among the separators returned, we keep one of minimum cost
with its cover. Any feasible separator $S$
leaves some root outside $S$ and separates that root from a vertex in
another component. The optimum for this tested pair costs at most
$\rho_H^*(S)$. Conversely, every returned separator is feasible for the
global problem. This proves optimality and justifies reporting infeasibility
if every test fails. We build the primal graph once. Multiplying
the bound of Theorem~\ref{thm:main} by at most
$(k+1)n$ tests gives $2^{O(k^2\log(k+2))}N^3\log^2 N$ bit operations.
\end{proof}

\section{Proofs for the separator structure}\label{app:structural}\label{sec:layers}

We use the notation of Section~\ref{vtwo:core-layers-bags}, with distinct,
connected and nonadjacent terminals $a,b$ in $F$.
\begin{proofresult}[\cite{MOR}, Lemma 2.4]{Lemma}{vtwo:chain}{lem:mor-chain}
\separatorChainStatement
\end{proofresult}
\begin{proof}
We follow Marx, O'Sullivan, and Razgon~\cite[Lemma~2.4]{MOR}.
Put $n=|\nodes(F)|$, $m=|\edges(F)|$ and $\kappa=\kappa_{a,b}(F)$.
We construct a \emph{network}, that is, a directed graph in which each directed
edge, or \emph{arc}, has a capacity specifying the maximum amount it can carry.
A directed path follows each arc from its source to its destination. We split each nonterminal $v$
into an entry node $v^-$
and an exit node $v^+$ joined by a unit arc $v^-\to v^+$ of capacity one.
For a terminal $v$ take $v^-=v^+=v$. Each edge $uv$ of $F$ gives
arcs $u^+\to v^-$ and $v^+\to u^-$ of capacity $n+1$.

A \emph{cut} consists of the arcs leaving a set $Y$ that contains $a$
and excludes $b$. Its capacity is the sum of their capacities.
An $a,b$-path in $F$ becomes a directed path by traversing each
internal vertex's entry-to-exit arc. Conversely, replacing each such
entry and exit pair on a directed $a,b$-path by its original vertex
gives an $a,b$-path in $F$. We delete the unit arcs of a minimum separator and let $Y$ be the set
of nodes still reachable from $a$. Since only deleted arcs leave this set,
the minimum cut capacity is at most $\kappa$. Moreover $\kappa\le n-2$ since
deleting all nonterminals separates $a,b$. A minimum cut therefore uses
only unit arcs, and deleting their vertices in $F$ separates $a,b$.
Thus the minimum cut capacity equals $\kappa$.

An $a,b$-flow assigns each arc an amount between zero and its capacity.
At every node except $a,b$, the amounts entering and leaving must sum
to the same value. The flow value is the net amount leaving $a$.
In the \emph{residual graph}, one can follow an arc forward if its flow can
be increased, and backward if its flow can be decreased. Starting with
zero flow, we find a residual path from $a$ to $b$ whenever one exists. We
change the flow along this path by the largest common amount allowed by all its
arcs. Capacities are integral, so each such change increases the flow
value by at least one. Conservation implies that the net flow leaving
any set containing $a$ and excluding $b$ is the flow value. Thus every
cut capacity bounds the flow value, and at most $\kappa$ changes are
possible.

Fix the resulting flow and its residual graph. Call a set \emph{closed}
if no residual arc leaves it. Let $R$ be the nodes reachable from $a$
and $T$ the nodes from which $b$ is reachable in the residual graph.
There is no residual $a,b$-path, so $R$ and $T$ are disjoint and $R$ is
closed. For each cut, its capacity equals the flow value precisely
when every outgoing arc carries its full capacity and every incoming
arc carries zero flow. This is exactly the condition that its set $Y$
is closed. The cut of $R$ therefore attains the flow value, so this
value is $\kappa$. Every closed set containing $a$ and excluding $b$
contains $R$ and avoids $T$.

In the residual graph outside $R\cup T$, the \emph{strongly connected
components} are the maximal sets of mutually reachable nodes. Replacing
each by one node and keeping only arcs between components gives a graph
without directed cycles. Start with $Y=R$. Add the components one at a time in an
order such that for every arc between two components its destination
is added before its source.
No component has an arc to $T$, for then its nodes could reach $b$.
Thus when a component is added, all its outgoing arcs lead to nodes
already in $Y$ or in that component. Every resulting $Y$ is closed and
its cut has capacity $\kappa$.

For each such $Y$ take $X=\{v:v^+\in Y\}$. Then $a\in X$ and
$b\notin X$. No vertex of $X$ is adjacent to $b$ in $F$, since the
corresponding arc to $b$ would leave $Y$ and have capacity $n+1$.
If $w\in N_F(X)$, choose its neighbor $v\in X$. The arc $v^+\to w^-$
also has capacity $n+1$, so $w^-\in Y$, while $w^+\notin Y$ because
$w\notin X$. Thus the unit arc corresponding to $w$ belongs to the cut. The boundary $N_F(X)$
itself separates $a$ from $b$ and so has at least $\kappa$ vertices.
The cut has capacity $\kappa$, hence its arcs correspond exactly to
the $\kappa$ vertices of $N_F(X)$.

We show that the boundaries obtained in this way contain every vertex
of every minimum separator $S$. Delete its $\kappa$
unit arcs and let $Y^*$ be the nodes still reachable from $a$ in the
network. The cut of $Y^*$ in the original network consists of deleted
arcs. Since every cut has capacity at least $\kappa$, all $\kappa$ deleted arcs
belong to this cut. In particular $Y^*$ is closed in the residual graph of
the fixed flow. For $v\in S$, we have $v^-\in Y^*$ and $v^+\notin Y^*$.
The unit arc $v^-\to v^+$ carries full flow, so its reverse is a
residual arc. Its endpoints belong to distinct strongly connected components
since no residual path can leave $Y^*$. Also $v^-\notin T$ and
$v^+\notin R$. The chain therefore contains a set $Y$ with $v^-\in Y$
and $v^+\notin Y$. Indeed, $v^-$ belongs to $R$ or to a component we
add, and $v^+$ belongs to $T$ or to a component we add later, since
the reverse arc goes from $v^+$ to $v^-$. For this $Y$ the unit arc of $v$
leaves $Y$, so its corresponding boundary $N_F(X)$ contains $v$.

The sets $X$ grow by inclusion. We first list the vertices whose exit nodes belong
to $R$ and then those whose exit nodes we add at each step. We omit empty
lists since they correspond to repeated sets, which also have the same boundary.
These lists give $X_1$ and the successive differences. The network has
$O(n+m)$ nodes and arcs. Each of at most $\kappa+1$ residual-path searches
takes $O(n+m)$ time. To find the strongly connected components, run a
depth-first search of the remaining nodes (follow unvisited successors,
backtracking when none remain). In the graph with all arcs reversed,
search again in decreasing order of the finishing times of the first
search. Each new traversal from an unvisited node gives a component.
Reversing their discovery order gives the order used above. The two traversals and the output
lists together take $O(n+m)$ time. Since $\kappa\ge1$, the total time is $O(\kappa(n+m))$.
\end{proof}

\begin{proofresult}{Lemma}{vtwo:bags}{lem:structure}
\layerStructureStatement
\end{proofresult}
\begin{proof}[Completion of the proof of Lemma~\ref{vtwo:bags}]
Section~\ref{vtwo:core-layers-bags} proves disjointness, the neighborhood
bound and the interval property of the bags containing each core vertex.
We first show that $L_i$ contains no core vertex.
Let $v\in L_i$. It differs from $b$ since $v\in X_{r+1}$, and from $a$
since $a\in S_0$ and $a$ belongs to every $X_j$ for $j\ge1$.
For $i\le j\le r$, membership in $X_i\subseteq X_j$ excludes $v$ from $S_j$.
If $v\in S_j$ for some $1\le j<i$, it has a neighbor in
$X_j\subseteq X_{i-1}$. Since $v\notin X_{i-1}$, this would put $v$
in $S_{i-1}$, contrary to $v\in L_i$. Thus $L_i\cap Z=\varnothing$.
Both terminals belong to every bag, and every other core vertex lies in a boundary
$S_j\subseteq B_j$.

For an edge $uv$ with $u,v\in Z$, take the first $i$ such that $X_i$ contains
either endpoint. Such an index exists since $X_{r+1}=\nodes(F){\setminus}\{b\}$.
Neither endpoint belongs to $X_{i-1}$. An endpoint in $X_i$ must belong
to $S_{i-1}$, since otherwise it would belong to $L_i$. An endpoint
outside $X_i$ has a neighbor inside $X_i$, so belongs to $S_i$ (at
$i=r+1$, it is $b\in S_{r+1}$). Thus both endpoints belong to $B_i$.
Finally, each $S_j$ has at most $\kappa$ vertices, including the singleton
endpoint sets since $\kappa\ge1$. Equation~\eqref{eq:LiBi} gives
$|B_i|\le 2\kappa+2$.
\end{proof}

\section{Correctness and running time of Search}\label{app:search-proofs}
\begin{proofresult}[Search for one template]{Theorem}{vtwo:search}{proof:fixed-template}
\fixedTemplateSearchStatement
\end{proofresult}

For a call with terminals $a,b$, let $\theta_0(a)=\LL$ and
$\theta_0(b)=\RR$. At the root, $(a,b)=(s,t)$.
We prove correctness in the following two lemmas and bound the running time in
Section~\ref{sec:search-runtime}.

\begin{lemma}[Soundness]\label{lem:search-soundness}
If the initial call returns an entry at $([p],[q],\theta_0)$, its stored
maps form a \hyperref[def:template-realization]{full realization} of $A$.
\end{lemma}
\begin{lemma}[Completeness]\label{lem:search-completeness}
If an inclusion-wise minimal $s,t$-separator \hyperref[def:template-realization]{realizes} $A$, the initial
call returns an entry at $([p],[q],\theta_0)$.
\end{lemma}

We prove these lemmas using the stronger guarantees of
Section~\ref{vtwo:search-correctness} for recursive calls.

\recursiveSearchGuarantees{}

\subsection{Validity of the stored maps}\label{sec:transitions}

\begin{proposition}\label{prop:interior-induced}
In every call, $U=\nodes(F){\setminus}\{a,b\}$ consists of original vertices, $F[U]=G[U]$,
and $d\ge0$. The rows in $J$ select vertices outside $U$.
Each available original hyperedge $e$ has exactly one record with trace $e\cap U$
and with $C_e$ equal to the rows in $J$ whose selected vertices belong to $e$.
\end{proposition}
\begin{proof}
At the root $F=G$, $J=\varnothing$, each original hyperedge has its own
record, and $d=p-\kappa_{s,t}(G)\ge0$. Suppose the claim holds for
a parent. The child's selectable vertices are $L_i\subseteq U$.
Its auxiliary graph adds only the two new terminals and their
incident edges to $F[L_i]=G[L_i]$. Its allowance is $d-1\ge0$.
The selected bag vertices $D_i$ lie in $U{\setminus} L_i$ and receive
distinct rows outside $J$ by Definition~\ref{def:admissible-bag-labeling}. Thus $J_i=J\cup\phi_i(D_i)$ gives exactly
the rows inherited by the child. For each record passed to the child,
\eqref{vtwo:inherit} keeps the identifier $e$, restricts $T_e$ to
$e\cap L_i$, and adds precisely the rows of $D_i\cap e$ to $C_e$.
Each passed identifier occurs once, even if two traces are equal.
\end{proof}

Let $\alpha_i,\beta_i$ be the row and witness maps of the layer entry
with rows $I_i$ and columns $W_i$. Its boundary $\{a_i,b_i\}$ has labels $\LL,\RR$.
For $L_i\ne\varnothing$, its row map $\alpha_i:I_i\to L_i$ is injective,
$I_i\subseteq[p]\setminus J_i$, and deleting $\alpha_i(I_i)$ separates $a_i,b_i$.
For each $j\in W_i$, the record of $\beta_i(j)$ in $\mathcal R'_i$ witnesses
$j$ under $\alpha_i$ (Definition~\ref{def:record-witness}).
Every column using a row of $I_i$ belongs to $W_i$. For an empty layer both maps are empty.
Write $T_e^{(i)},C_e^{(i)}$ for the trace and inherited rows of the updated record for $e$.

Let $(\alpha,\beta)$ be the maps of the prefix entry.
For the entry inserted by line~\ref{vtwo:line-store} of Algorithm~\ref{vtwo:search-table},
let $\beta_B(j)$ be the original hyperedge saved for $j\in W_i^B$ in line~\ref{vtwo:line-piece-records}.
The two stored maps are
\begin{align}
 \alpha'(z)&=
 \begin{cases}
 \alpha(z) & z\in I,\\
 (\phi_i|_{D_i{\setminus} C_{i-1}})^{-1}(z) & z\in R_i,\\
 \alpha_i(z)&z\in I_i,
 \end{cases}\label{eq:transition-alpha}\\
 \beta'(j)&=
 \begin{cases}
 \beta(j)&j\in W,\\
 \beta_i(j)&j\in W_i{\setminus} W,\\
 \beta_B(j)&j\in W_i^B{\setminus}(W\cup W_i).
 \end{cases}\label{eq:transition-beta}
\end{align}

\begin{lemma}[Combining table entries]\label{lem:partial-combination}
Fix a prefix entry of $\mathcal T_{i-1}$ and a layer entry of
$\mathcal Q_{i,\phi_i}$ for an admissible bag labeling $\phi_i$. If the
tests in lines~\ref{vtwo:line-combine}--\ref{vtwo:line-check-boundary} of
Algorithm~\ref{vtwo:search-table} hold, the index~\eqref{vtwo:transition}
and maps~\eqref{eq:transition-alpha}--\eqref{eq:transition-beta}
satisfy Definition~\ref{def:prefix-entry} on $F[P_i]$ with boundary $C_i$.
\end{lemma}
\begin{proof}
Write $S=\alpha(I)$ and $K_i=\alpha_i(I_i)$ for the vertices of
the two input entries. The overlap of $P_{i-1}$ with the new
piece is $C_{i-1}$, by Lemma~\ref{vtwo:prefix} for $i>1$ and by
$P_0=C_0=\{a,b\}\subseteq B_1$ for $i=1$. Thus the new selection is
the disjoint union
\[
             S'=S\,\dot\cup\,(D_i{\setminus} C_{i-1})\,\dot\cup\,K_i .
\]
The row sets $I,R_i,I_i$ of these three parts are disjoint and avoid
$J$. The bag labels agree with the old row map on every selected vertex of $C_{i-1}$
by line~\ref{vtwo:line-combine}. Within each of the three parts the
row map is injective, and distinct parts have disjoint vertex sets.
Hence the combined row map $\alpha'$ is injective and
satisfies $\alpha'(\phi_i(v))=v$ for each $v\in D_i$. In particular, the
selected vertices on $C_i\subseteq B_i$ are precisely $D_i\cap C_i$,
with the prescribed rows.

To prove separation, consider a component of $F[P_{i-1}]\sminus S$.
By Definition~\ref{def:prefix-entry}, all boundary vertices in the
component have the same side label. We give this label to every vertex
of the component, and use $\LL$ if it has no boundary vertex. In the
new piece each surviving bag edge joins equal labels
by condition~(\ref{cond:bag-edges}) of Definition~\ref{def:admissible-bag-labeling}. Let $C$ be a component of $F[L_i]\sminus K_i$.
If $C$ has neighbors in $F$ of both side labels in $B_i{\setminus}D_i$, then
both $a_i$ and $b_i$ have neighbors in $C$ in the auxiliary graph.
Since $C$ is connected, this gives an $a_i,b_i$-path avoiding $K_i$, contradicting separation in the layer entry.
We give $C$ the common label of its neighbors in $B_i{\setminus}D_i$, or $\LL$
if it has none. Every edge in the new piece now joins equal
labels after deletion. The old and new labels agree on each surviving
$v\in C_{i-1}$ because $\theta(v)=\phi_i(v)$.
No edge joins the two parts outside this overlap, by Lemma~\ref{vtwo:prefix}
for $i>1$ and $P_0=C_0$ for $i=1$.
Hence no path in $F[P_i]\sminus S'$ joins opposite labels on $C_i$.

For column witnesses there are three possible sources. For $j\in W$, the same original
hyperedge $\beta(j)$ still witnesses $j$ because $\alpha'$ extends $\alpha$.
For $j\in W_i^B$, the bag witness passes the test in line~\ref{vtwo:line-piece-records}, and
$\alpha'(\phi_i(v))=v$ for each $v\in D_i$. For $j\in W_i$, take the
parent record with the identifier $e=\beta_i(j)$. The child witness
test with the updated record~\eqref{vtwo:inherit} gives
\[
 A_j\subseteq C_e\cup\phi_i(T_e\cap D_i)
                  \cup\alpha_i^{-1}(K_i\cap T_e)
     \subseteq C_e\cup(\alpha')^{-1}(S'\cap T_e).
\]
The second inclusion uses the bag assignments just verified and
$\alpha'|_{I_i}=\alpha_i$. The earlier witnesses still come from processed pieces, and the new
witnesses come from this bag or layer. Thus every choice made by
\eqref{eq:transition-beta} satisfies
the witness condition of Definition~\ref{def:prefix-entry} for its own original hyperedge.
Line~\ref{vtwo:line-check-boundary} checks the cap on $|I'|$ and the boundary condition for every $j\notin W'$.
\end{proof}

\begin{proof}[Proof of Lemma~\ref{lem:search-soundness}]
We prove by induction on $d$ that, for nonadjacent terminals, every returned entry
satisfies the soundness guarantee in Section~\ref{vtwo:search-correctness} on the entire graph of the call with boundary $\{a,b\}$. If the terminals are adjacent,
the algorithm returns no entry. If they are disconnected, it returns the empty selection,
which separates them, with the original hyperedge witnesses specified
in line~\ref{vtwo:line-base-witness}. A call with $\kappa=\kappa_{a,b}(F)>p-|J|$ returns no entry.

Consider a remaining call. If $L_i=\varnothing$, its layer table has
the valid empty entry on two isolated terminals. The layer has
no assigned records and makes no recursive call. For $L_i\ne\varnothing$
and $d=0$, lines~\ref{vtwo:line-layer-disconnected}--\ref{vtwo:line-layer-connected} of
Algorithm~\ref{vtwo:search-table} fill the layer table with the disconnected-terminal entry
from the updated records if $a_i,b_i$ are disconnected, and leave it empty otherwise. For
$L_i\ne\varnothing$ and $d>0$, Proposition~\ref{prop:interior-induced}
and the induction hypothesis at $d-1$ validate every returned layer
entry. These cases include the base $d=0$.

We now proceed by induction on the number of pieces processed. The empty maps in
$\mathcal T_0$ give a valid entry since $a,b$ are nonadjacent.
Lemma~\ref{lem:partial-combination} applies to each retained
transition and proves validity in $\mathcal T_i$. At the final boundary
$C_{r+1}=\{a,b\}$, the side condition gives separation of $a$ and $b$,
and every column using a selected row belongs to $W$ because neither terminal has a row label.
This completes the induction. At the root all $C_e$ are empty.
The full index uses all rows on distinct nonterminal vertices, and
$\alpha(A_j)\subseteq\beta(j)$ for every column by Definition~\ref{def:record-witness}.
\end{proof}

\subsection{Representing every minimal target}

\begin{proposition}\label{prop:cover-information}
In a call, let $I\subseteq[p]{\setminus}J$ and assign these rows by an
injective map $\alpha:I\to U$. Set $K=\alpha(I)$. Suppose the bag assignment
$\phi_i$ gives each vertex $v\in D_i=K\cap B_i$ the row $\alpha^{-1}(v)$
and gives a side label to every other bag vertex.
For every record assigned to $L_i$, update~\eqref{vtwo:inherit} preserves
the set of rows available to its original edge according to
\begin{equation}\label{eq:cover-preserved}
 C_e\cup\alpha^{-1}(K\cap T_e)
   =C_e^{(i)}\cup\alpha^{-1}(K\cap T_e^{(i)}).
\end{equation}
For a record assigned to $B_i$, the same set equals
$C_e\cup\phi_i(D_i\cap T_e)$.
\end{proposition}
\begin{proof}
A layer record has $T_e\subseteq B_i\cup L_i$, with bag and layer
disjoint. Thus $K\cap T_e$ is the disjoint union of $D_i\cap T_e$
and $K\cap(T_e\cap L_i)$. Their row sets are
$\phi_i(D_i\cap T_e)$ and $\alpha^{-1}(K\cap T_e^{(i)})$,
respectively. Equation~\eqref{vtwo:inherit} adds the first set to $C_e$
for the same edge. For a record assigned to the bag, $T_e\subseteq B_i$, so only
$D_i\cap T_e$ contributes.
\end{proof}

\begin{proof}[Proof of Lemma~\ref{lem:search-completeness}]
We prove the recursive completeness guarantee of Section~\ref{vtwo:search-correctness},
writing $\alpha,I$ for $\alpha_K,I_K$.
Fix a call with nonadjacent terminals and a minimal $a,b$-separator
$K$, with $|K|\le h$, assigned rows by a bijection
$\alpha:I\to K$, $I\subseteq[p]{\setminus} J$. Let $W(K,\alpha)$ be
the columns witnessed for this selection by the available records,
as specified by Definition~\ref{def:record-witness}. Assume
\begin{equation}\label{eq:target-condition}
\{j\in[q]: A_j\cap I\ne\varnothing\}\subseteq W(K,\alpha).
\end{equation}
The required entry has row set exactly $I$ and witnesses \emph{at
least} the columns in $W(K,\alpha)$.

We proceed by induction on $d$. If the terminals are disconnected, $K=\varnothing$
by minimality, and line~\ref{vtwo:line-disconnected} returns precisely
$W(K,\alpha)$. Adjacent terminals have no separator, and
$\kappa>p-|J|$ precludes a target of the prescribed size. In the
remaining case, each occurrence of a bag vertex $v$ receives the label
\begin{equation}\label{eq:phii}
 \phi_i(v)=
 \begin{cases}
  \alpha^{-1}(v), & v\in K\cap B_i,\\
  \LL, & v\in B_i{\setminus} K\text{ reachable from }a\text{ in }F\sminus K,\\
  \RR, & \text{otherwise}.
 \end{cases}
\end{equation}
These maps satisfy Definition~\ref{def:admissible-bag-labeling}. The rows are
distinct by injectivity of $\alpha$, and $K$ separates $a$ from $b$, giving the prescribed
terminal labels. The endpoints of each surviving bag edge are either both reachable
from $a$ in $F\sminus K$ or both unreachable, so they receive the same side label.

\emph{The child induction.}
Put $K_i=K\cap L_i$ and $I_i=\alpha^{-1}(K_i)$. We need a layer
entry with rows $I_i$ once the algorithm computes the table for $\phi_i$.
It must witness every $j$ for which
\begin{equation}\label{eq:complete-layer-columns}
 \text{some record }(e,T_e,C_e)\text{ assigned to }L_i
 \text{ satisfies }\quad A_j\subseteq C_e\cup\alpha^{-1}(K\cap T_e).
\end{equation}
By Lemma~\ref{vtwo:excess}, $K_i$ is a minimal separator in
$F_{i,\phi_i}$. If $L_i$ is empty, its table has the empty selection
and there are no layer records. If $L_i$ is nonempty but $K_i$ is
empty, its auxiliary terminals are disconnected. At $d=0$ the algorithm fills
the layer table directly, and at $d>0$ the child returns its disconnected-terminal entry.
Both select no rows and witness every $j$ with $A_j\subseteq C_e^{(i)}$ for some
updated record. These include all columns in~\eqref{eq:complete-layer-columns}
by~\eqref{eq:cover-preserved}.

Suppose $K_i\ne\varnothing$. Writing $\kappa_i$ for the minimum
separator size in $F_{i,\phi_i}$, the excess lemma gives
\[
 0\le |K_i|-\kappa_i\le |K|-\kappa_{a,b}(F)-1\le d-1.
\]
In particular $d>0$. The target's layer and bag vertices are disjoint,
and their rows avoid $J$. Hence $I_i\cap J_i=\varnothing$ and
$|I_i|+|J_i|=|K_i|+|K\cap B_i|+|J|\le |K|+|J|\le p$.
Thus $K_i$ fits both the excess and row bounds of the child call.

Let $z\in A_j\cap I_i$. By~\eqref{eq:target-condition}, there is
a record in the parent call witnessing $j$. Since $z\notin J$ and
$C_e\subseteq J$, that record has $\alpha(z)\in T_e$. Its trace meets
$L_i$ at $\alpha(z)$, so it is assigned to this layer.
By~\eqref{eq:cover-preserved}, the updated record witnesses the same column in the
child under the restricted map $\alpha|_{I_i}$. Thus the child satisfies the hypothesis
concerning the columns. Apply the induction hypothesis at $d-1$ to obtain
exactly $I_i$ and at least all columns witnessed for $K_i$ by the
child records. Again by~\eqref{eq:cover-preserved}, these include
every column in~\eqref{eq:complete-layer-columns}. This proves the
layer claim for all cases, including $d=0$.

\emph{The prefix induction.}
For $1\le i\le r+1$, we show that $\mathcal T_i$ has an index with row set
$\alpha^{-1}(K\cap P_i)$, boundary labels $\phi_i|_{C_i}$, and a
column set $W$ with the property below for each record and each $j\in[q]$.
\begin{equation}\label{eq:complete-prefix-columns}
 \left.
 \begin{aligned}
 (e,T_e,C_e)&\text{ is assigned to one of the first }i\text{ pieces},\\
 A_j&\subseteq C_e\cup\alpha^{-1}(K\cap T_e)
 \end{aligned}
 \right\}\quad\Longrightarrow\quad j\in W .
\end{equation}
We start at $i=0$ with index $(\varnothing,\varnothing,\theta_0)$. For the induction step take such an index from $\mathcal T_{i-1}$
and the assignment~\eqref{eq:phii}. The boundary labels agree. Lemma~\ref{vtwo:prefix} gives
$P_{i-1}\cap(B_i\cup L_i)=C_{i-1}$ for $i>1$, also true directly
at $i=1$. The rows newly required for the bag and layer therefore
belong to vertices in the disjoint sets $K\cap(B_i{\setminus} C_{i-1})$
and $K_i$, both outside $P_{i-1}$. Since $\alpha$ is injective, the
new bag rows are free in the prefix. The algorithm therefore computes
$\mathcal Q_{i,\phi_i}$, which by the layer argument contains the required
entry. Its rows are disjoint from the old prefix rows and the new bag rows.
The union of the three row sets is
$\alpha^{-1}(K\cap P_i)$ and has size at most $h$.
Earlier columns remain in $W'$. Each qualifying record of the current
piece contributes its column to $W_i^B$ by Proposition~\ref{prop:cover-information}
or to $W_i$ by the layer claim. This establishes~\eqref{eq:complete-prefix-columns}
for $W'=W\cup W_i^B\cup W_i$.

For the last test, let $z$ be a used row of column $j$ whose target
vertex $\alpha(z)$ lies in $P_i{\setminus} C_i$. By~\eqref{eq:target-condition},
$j$ has a witnessing record. As $z\notin C_e$, its trace contains
$\alpha(z)$. For $i\le r$ any later record has its trace in $Q_i$,
and $P_i\cap Q_i=C_i$. Hence this record was assigned to one of the
first $i$ pieces. For $i=r+1$ all records have been processed.
Equation~\eqref{eq:complete-prefix-columns} now gives $j\in W'$.
Consequently every used row of an unwitnessed column is a row of
$D_i\cap C_i$, as required by line~\ref{vtwo:line-check-boundary}.

For fixed $\phi_i$, the checks in lines~\ref{vtwo:line-combine}--\ref{vtwo:line-check-boundary}
of Algorithm~\ref{vtwo:search-table} and the resulting index depend only on the
prefix and layer indices. By Lemma~\ref{lem:partial-combination}, we may therefore use
any valid maps stored at these indices. If an entry witnesses additional
columns, the boundary test applies to fewer columns and still succeeds.
Thus after line~\ref{vtwo:line-store} of Algorithm~\ref{vtwo:search-table},
the table contains an index with the required rows and at least the
required columns, even if it already held different maps at that index. At the last piece the
row set is $I$ and~\eqref{eq:complete-prefix-columns} gives
$W\supseteq W(K,\alpha)$. This completes both inductions.

At the root take a minimal separator $K$ \hyperref[def:template-realization]{realizing} $A$. Its row set is $I=[p]$ and
$|K|=p=h$. Every original hyperedge has a record and each column
has a witness, so $W(K,\alpha)=[q]$. The asserted full index follows.
\end{proof}

\subsection{Running time for one template}\label{sec:search-runtime}

\begin{proofresult}[Work per call]{Lemma}{vtwo:work-per-call}{proof:work-per-call}
\workPerCallStatement
\end{proofresult}
\begin{proof}
We use the consecutive vertex and hyperedge numbers of Appendix~\ref{app:templates}.
Write $F=F_u$ and $n_u=|\nodes(F)|$. By Proposition~\ref{prop:interior-induced},
$n_u\le |\nodes(H)|+2$, and there are at most $N$ records with
$\sum_{(e,T_e,C_e)\in\mathcal R}|T_e|\le N$. We number the vertices of
$F$ locally, including its two terminals. We keep an array mapping
original vertices in this call to their local numbers, and store both
adjacency lists and an $n_u\times n_u$ adjacency matrix.
This takes $O(N+n_u^2)$ operations and allows us to test adjacency in
one operation, including adjacency to a new terminal.

\emph{Computing the pieces.}
We first test adjacency and connectivity. If the terminals are disconnected,
we scan the records, testing each against at most $q$ columns of $p$ rows
each. For connected, nonadjacent terminals, we stop the flow computation
in Lemma~\ref{vtwo:chain} as soon as the flow exceeds $p-|J|$.
At this point every separator requires more than $p-|J|$ vertices,
and we return the empty table. Otherwise, at most $p-|J|$ augmentations
and one unsuccessful path search give the minimum separator size $\kappa$.
In either case the flow computation takes $O((p+1)n_u^2)$ operations.
When $\kappa\le p-|J|$, this bound also suffices to list all $X_i,S_i$
by Proposition~\ref{vtwo:explicit-chain}. We form the bags, layers and their
membership arrays in $O(n_u^2)$ operations by~\eqref{eq:LiBi}. To assign a
record to a piece we first test whether its trace meets a layer and,
if so, which one. Otherwise we find the first bag containing the trace.
Even scanning all the traces once per piece takes $O(n_u N)$ operations.

\emph{Computing the tables.}
Each bag and each boundary has at most $2p+2$ vertices. Hence there are
at most $X=(p+2)^{2p+2}$ bag assignments and $2^{p+q}X$ prefix indices
per piece. The terminal labels in a layer table are fixed, giving at most
$2^{p+q}$ layer indices. For each assignment we inspect at most
$(2p+2)^2$ pairs for the bag-edge test in
Definition~\ref{def:admissible-bag-labeling}(\ref{cond:bag-edges}).
We scan the prefix indices as in line~\ref{vtwo:line-check-prefix} of
Algorithm~\ref{vtwo:search-table}. If one passes, we compute the bag
witnesses and prepare the layer table once. Scanning the records and
their traces, testing columns, and forming the child records by
\eqref{vtwo:inherit} takes $p^{O(1)}N$ operations per assignment.

How much time do we spend constructing the layer graphs?
For each $v\in L_i$ we test its adjacency to the vertices of $L_i$ and
to those of $B_i$. The latter tests determine its adjacencies to the
new terminals. This takes $O(|L_i|^2+(p+1)|L_i|)$ operations for each
assignment if $L_i\ne\varnothing$, including the connectivity test
when $d=0$. Since the layers are disjoint, we spend at most
\[
 O\left(X\sum_i \bigl(|L_i|^2+(p+1)|L_i|\bigr)\right)
     =O\left(X(n_u^2+(p+1)n_u)\right)
\]
operations on these graphs in the entire call.

For each piece we try at most $2^{2(p+q)}X^2$ combinations of a bag
assignment, a prefix entry and a layer entry. The tests in
lines~\ref{vtwo:line-combine}--\ref{vtwo:line-check-boundary} take
$p^{O(1)}$ operations per combination, and storing the maps copies at
most $p+q$ identifiers. Even a linear scan for the new index costs
at most $2^{p+q}X p^{O(1)}$ operations. Since $q\le p$, there are at
most $n_u$ pieces and $n_u^2=O(n_uN)$, the call uses
$2^{O(p\log(p+2))}n_uN$ operations, excluding its recursive calls.

\emph{Bit complexity.}
Graph identifiers and counters use $O(\log N)$ bits.
The capacities in Lemma~\ref{vtwo:chain} are at most $n_u+1$, so
capacities and flow values have the same bit bound.
We complete each child before starting the next and retain only its
returned table. Reusing the child's remaining storage, we need space
for at most $p+1$ active calls. The graph, records and tables of each
call occupy at most $2^{O(p\log(p+2))}N^{O(1)}$ words, by the counts above.
Thus addresses and data, including sets of rows and columns, use
$O(p\log(p+2)+\log N)$ bits. We charge the lengths of the address and
data for a memory access and at most quadratic time in this bit length
for elementary arithmetic. Each operation therefore costs at most
$p^{O(1)}\log^2 N$ bit operations, proving the lemma.
\end{proof}

Each recursive call decreases $d$ and every loop is finite, so the search
terminates. Section~\ref{vtwo:runtime} sums the work of
Lemma~\ref{vtwo:work-per-call} over the recursion tree. If the input to
\textsc{Search} still uses the original identifiers, we can number the
vertices and hyperedges and rebuild $G$ in $O(N^2\log^2 N)$ bit operations
as in Appendix~\ref{app:templates}. At the root,
$\kappa_{s,t}(G)\le p$ by the hypothesis of Theorem~\ref{vtwo:search}.
Hence computing the initial allowance takes at most $p+1$ path searches,
or $O((p+1)N^2\log^2 N)$ bit operations. We initialize the records in
one incidence-list scan. To retrieve the result we scan at most $2^{p+q}$
final indices and copy at most $p+q$ identifiers. These costs fit the
bound in Theorem~\ref{vtwo:search}.

\section{Searching bags arranged in a tree}
\label{vtwo:app-baseline}

Let $G$ be the primal graph of $H$. We retain a set $D$ containing $s,t$ and every minimal $s,t$-separator
of size at most $k$. The \emph{torso} of $G$ on $D$ joins two distinct
vertices of $D$ whenever a path in $G$ between them has all internal
vertices outside $D$. The \emph{width} of a graph tree decomposition is its largest bag size
minus one. The graph's \emph{treewidth} is the minimum such width.
We choose $D$ so its torso has treewidth bounded in terms of $k$.

\emph{How large must the bags be?}
Consider the following variant of the example of Marx, O'Sullivan,
and Razgon~\cite[Remark~2.14]{MOR}. Take a complete binary tree
of depth $k-1$ rooted at $s$, for $k\ge2$. Make its leaves a clique
and join each leaf to a new vertex $t$. Take the graph edges as binary
hyperedges. Fix a leaf $x$. Select $x$ and, for each internal vertex
on the path from $s$ to $x$, its child off the path. These $k$ vertices
separate $s$ from $t$. Restoring $x$ opens the path through $x$.
Restoring any other selected vertex opens a path through its subtree
to a leaf and then to $t$. Thus the separator is minimal. Consequently
$D$ contains every leaf. The torso contains a clique of size $2^{k-1}$,
which must occur in a single bag by the subtree argument below.
This holds for every choice of $D$ containing all the indicated separators.

\begin{proposition}\label{vtwo:baseline}
\baselineStatement.
\end{proposition}
\begin{proof}
\emph{Which vertices to retain.}
After the preliminary tests of Algorithm~\ref{vtwo:outer}, the terminals
are connected and nonadjacent and $1\le\kappa_{s,t}(G)\le k$.
We use the construction of Marx, O'Sullivan, and Razgon~\cite[Lemma~2.11]{MOR}
with a global size bound $k$. In a call whose minimum separator size is
$\lambda$, use an excess allowance $d$. The vertices to be retained must
include both terminals and all vertices of every minimal separator of
size at most $\min(k,\lambda+d)$. Initially $d=k-\kappa_{s,t}(G)$.

We retain the core of Section~\ref{vtwo:structure-section}. If $d=0$, every
separator under consideration is minimum and is already contained in the
core. Otherwise, for each nonempty layer $L_i$, try each ordered pair of
disjoint nonempty subsets of $S_{i-1}\cup S_i$. Restrict the graph to the
layer and these two subsets. Replace each subset by one terminal,
retaining every edge between distinct resulting vertices. Thus the nonterminals of this child are
exactly $L_i$. For each minimal parent separator $K$ under consideration
with $K\cap L_i\ne\varnothing$, the proof of Claim~2.12
of~\cite{MOR} shows that for one of the pairs we consider, $K\cap L_i$ is a minimal
child separator of excess at most $d-1$.

If the child terminals are disconnected, their only minimal separator is
empty. If their minimum separator size $\lambda'$ exceeds $k$ (including
$\lambda'=\infty$), no separator in the child qualifies. Skip these
children. For each remaining child we recurse with allowance
$\min(d-1,k-\lambda')$. The intersection $K\cap L_i$ meets both bounds
because its excess is at most $d-1$ and its size is at most $k$.
We add to the parent's core the nonterminals retained by each
child. Induction on $d$ now gives the required containment at the root.

\emph{Width and construction time.}
Let $h_d$ bound one plus the treewidth of the torso on the retained set
for any call of allowance at most $d$. We may take
\[
 h_0=2k+2,\qquad h_d=2k+2+3^{2k}h_{d-1}\quad(d\geq1).
\]
The ordered bags of Lemma~\ref{vtwo:bags} cover every core edge and contain
each core vertex consecutively. Every added torso edge passes through one
component outside the core, so both endpoints lie in its layer bag. Arranged
along a path, the bags therefore decompose the core torso and have size at most $2k+2$.
For the second bound, consider a layer. There are at most $2k$ vertices
in $S_{i-1}\cup S_i$. Each can belong to the first subset, the second,
or neither, giving at most $3^{2k}$ children. For the vertices retained
by one child, every torso edge obtained by a path inside the layer is
also an edge of the child's torso. By Theorem~2.1 and Lemma~2.8 of~\cite{MOR}, one
plus the treewidth of the torso for the union of these retained sets
is at most the sum of the child bounds. Each component outside the core lies
in a single layer. By Lemma~2.9 of~\cite{MOR}, it suffices to add the
maximum of the component bounds to the core bound, giving the displayed
recurrence. Since $d\le k$, we have $h_d\le 2^{O(k^2)}$.

As in Lemma~\ref{vtwo:tree}, each original nonterminal belongs to at most
one layer per parent, hence to at most $(3^{2k})^z$ calls at depth $z$.
Charging each nonroot call to a vertex of its nonempty layer gives at most
$(k+1)|\nodes(G)|3^{2k^2}$ calls in total.
Each uses $3^{2k}N^{O(1)}$ time of its own, including the tests that
skip children.

\emph{How the reduced graph represents a \hyperref[def:template-realization]{realization}.}
For $S\subseteq D{\setminus}\{s,t\}$, omitting vertices outside $D$
from the vertex sequence of an $s,t$-path in $G\sminus S$ gives a torso path avoiding $S$.
Conversely, expanding the edges of any such torso path gives a walk in
$G\sminus S$, since the internal vertices of each expansion avoid $D$.
Thus the torso preserves separation. To construct the torso, we start with
$G[D]$ and, for each component of $G\sminus D$, join every pair of its neighbors in $D$.
With $h=h_{k-\kappa_{s,t}(G)}=2^{O(k^2)}$ as the treewidth bound, Theorem~1 of
Bodlaender et al.~\cite{Bodlaender2016} constructs a tree decomposition
of width at most $5h+4$ in $2^{O(h)}|D|$ time.

Given a $p\times q$ template, we seek an assignment of distinct
nonterminals in $D$ to its rows. The remaining vertices of $D$ receive one of two side labels,
with $s$ labeled $\LL$ and $t$ labeled $\RR$. We forbid an edge of the
torso between opposite sides. Thus the vertices assigned rows separate
$s,t$ in the torso. Conversely, given a separator in $D$, label the
vertices reachable from $s$ after its deletion by $\LL$ and the remaining
surviving vertices by $\RR$.

\emph{Witnessing columns.}
For each original hyperedge $e$, assign its trace $e\cap D$ to one bag
containing it. Such a bag exists since the trace is a clique in the torso.
Indeed, the subtrees of bags containing the vertices of a nonempty clique
intersect pairwise. Root the tree and in each subtree mark its node
closest to the root. Choose a deepest marked node $x$. For any other
subtree, the path from the root to a common node of the two subtrees
passes through $x$ after or at the other marked node. Thus $x$ belongs
to every subtree. Empty traces may be discarded since each column has
a marked row. At the chosen bag for $e$, we can determine exactly which
columns $e$ witnesses by inspecting the rows assigned to vertices in $e$.

\emph{Searching the bags.}
We process the tree from the leaves to the root. To do so,
we first give the tree an empty root and empty leaves. To pass from a
child bag to its parent, remove one vertex at a time down to their
intersection, then add the missing parent vertices one at a time. Call
these steps \emph{forgetting} and \emph{introducing} a vertex, respectively.
Replace branching by binary \emph{joins}, where a parent and its two
children have identical bags. Add a copy of a bag to test each torso edge exactly once at a bag containing its endpoints. These
changes preserve the width.

Similarly, add one copy of the chosen bag to test each nonempty trace.
For each bag labeling store the set of rows already forgotten below this
bag and the set of columns witnessed by traces tested in its subtree.
Store one realizing assignment per index, including a witness for each
recorded column.

At an empty leaf both sets are empty. On introducing a vertex try each
allowed label, requiring a row to be absent from both the bag and the
forgotten set. On forgetting a vertex add its row, if any, to that set.
Reject a tested edge with opposite side labels. When testing a trace,
add every column $j$ for which the trace contains a vertex assigned
row $i$ for each $i\in A_j$. At a join require identical bag assignments
and disjoint forgotten sets. Take the unions of the forgotten sets
and of the witnessed sets, retaining one witness per column.

By induction, each entry represents a labeling of the subtree satisfying
all tests performed there, with distinct rows on the selected vertices.
Indeed, a newly introduced vertex occurs nowhere below its introduction,
and the vertices common to two child subtrees at a join are precisely
the bag vertices. Thus the tests exclude exactly the conflicts when
extending or combining assignments. Conversely, restricting any valid
labeling gives compatible entries with these same indices. All later
tests use only the bag labeling and the two sets. Hence keeping one
representative suffices. At the empty root we require all rows forgotten
and all columns witnessed. By the path equivalence above, the root test succeeds exactly when
a full realization on $D$ exists. Every minimal optimum survives
in $D$, so minimizing $(\gamma(A),p)$ and recovering the cover as in
Algorithm~\ref{vtwo:outer} gives the desired answer.

For a decomposition of maximum bag size $w$, there are at most
$(p+2)^w2^{p+q}$ indices per bag. Trying pairs at a join squares this
bound. The number of bags after the changes is polynomial in the size
of the given decomposition and the input. Here $w\le5h+5$ and the
decomposition has at most $2^{O(h)}N^{O(1)}$ bags. Substituting
$h=2^{O(k^2)}$ and including the template computations proves the bound.
\end{proof}

\section{From separators to tree decompositions}\label{app:fhw}

\begin{proofresult}[Fractional hypertree-width approximation]{Theorem}{thm:fhw-approx}{proof:fhw-approx}
\fhwApproximationStatement
\end{proofresult}

We use the observation of RALPH~\cite[Lemma~5.1]{Ralph}
(see also~\cite[Observation~21]{Surianarayanan2025}) that we can meet
a connected set while balancing its neighbors. We give the argument for
fractional covers. For edge weights see Korchemna et al.~\cite[Lemma~6.1]{KorchemnaLSSX2024}.

Let $G$ be the primal graph of $H$. In $H[U]$ we restrict each hyperedge
to $U\subseteq\nodes(H)$, retaining its identifier. Thus
$\rho_{H[U]}^*(Y)=\cost(Y)$ for $Y\subseteq U$, since the incidences on
$Y$ are unchanged. Restricting the bags to $U$ cannot increase the width.

If $\nodes(H)=\varnothing$, return one empty bag. Otherwise some bag
is nonempty and costs at least one. A bag containing a vertex in no hyperedge costs
infinity. We can thus report $\mathrm{fhw}(H)>b$ if $b<1$ or some vertex
is in no hyperedge. Henceforth $b\ge1$ and every vertex is covered.

\subsection{Balancing the variables shared with the parent}

\begin{lemma}\label{lem:fhw-two-groups}
Let $C$ be a nonempty connected vertex set in $G$, $S=N_G(C)$,
$U=C\cup S$, and $W=\cost(S)$. If $\mathrm{fhw}(H[U])\le b$, then
there is a set $X\subseteq U$ of cost at most $b$ that meets $C$ and
satisfies $\cost(S\cap A)\le W/2$ for every component $A$ of
$G[U]\sminus X$.
\end{lemma}
\begin{proof}
Take a decomposition of $H[U]$ of fractional width at most $b$.
The nodes whose bags meet $C$ induce a subtree $T$. Indeed, the bags
of each vertex form a subtree, and adjacent vertices have a common bag.
Since $C$ is connected, the union of these subtrees is connected.
Each vertex of $S$ also occurs in $T$ since it has a neighbor in $C$.

Take an optimal fractional cover of $S$. For each hyperedge $e$ of
positive weight choose a node whose bag contains $e\cap U$. If the node
lies outside $T$, move to the nearest node of $T$. Its bag still contains
$e\cap S$. To see this, fix $v\in e\cap S$. The path from the chosen
node to any occurrence of $v$ in $T$ enters $T$ at this nearest node
and every bag on the path contains $v$.

Place the weight of $e$ at the resulting node of $T$, adding weights
placed at the same node. There is a node $x$ of $T$ such that every
component of $T\sminus\{x\}$ has weight at most $W/2$. Starting at any
node, move into a neighboring component of weight greater than $W/2$
whenever one exists. The other side of the traversed edge then has
weight less than $W/2$, so we never traverse an edge twice.

Let $X$ be the bag at $x$. It meets $C$ and costs at most $b$.
The nodes whose bags meet a component $A$ of $G[U]\sminus X$ form
a connected subtree avoiding $x$. For every $v\in S\cap A$, all
the weight covering $v$ was placed at nodes of this subtree in $T$.
Thus if $S\cap A$ is nonempty, the weights in a single component of
$T\sminus\{x\}$ cover it, proving the assertion.
\end{proof}

\paragraph{How many groups do we need to separate?}
Consider the nonempty sets $S\cap A$ in the lemma. No original
hyperedge meets two different components outside $X$. Thus the costs
of these sets add up to $\cost(S\setminus X)\le W$. Merging any two
groups adds their costs and keeps each component's surviving vertices
of $S$ together. Whenever at least three groups remain, the two cheapest
together cost at most $2W/3$, by averaging. We can therefore obtain
two groups of cost at most $2W/3$ each.
We use empty groups if there are fewer groups than required.
Equality is needed when three sets $S\cap A$ each cost $W/3$.
Merging any two then gives cost exactly $2W/3$.

\subsection{The recursive construction}

If the boundary is empty, the empty set already satisfies the balance
condition. To ensure progress, we guess a vertex of the connected set
that the cut must contain. Lemma~\ref{lem:fhw-two-groups} allows us to do so.

Start a call on each connected component $C$ of $G$ and join the
resulting roots to an empty root. In each call recompute
$S=N_G(C)$ in the original graph and set $U=C\cup S$. We maintain $\cost(S)\le 3b$,
which holds initially since $S=\varnothing$. The call must return a
decomposition of $H[U]$ with $S$ in its root bag and width at most
$4b$, or certify $\mathrm{fhw}(H[U])>b$.

Try every $v\in C$ and every assignment of the vertices of $S$
to the sets $D,L_1,L_2$, allowing empty sets. Require $\cost(L_j)\le 2W/3$ for $j=1,2$, where $W=\cost(S)$.
We look for $X\subseteq U$ of cost at most $b$ satisfying
\begin{equation}\label{eq:width-choice}
 v\in X,\qquad X\cap S=D,\qquad
 \text{no component of }G[U]\sminus X\text{ meets both }L_1\text{ and }L_2.
\end{equation}
We stop at the first success. If all choices fail, Lemma~\ref{lem:fhw-two-groups}
and the merging argument imply $\mathrm{fhw}(H[U])>b$. Indeed, for the
bag in the lemma we could have chosen any $v\in X\cap C$, taken $D=X\cap S$
and grouped the remaining vertices of $S$ as above. Any solution of~\eqref{eq:width-choice}
of cost at most $b$ suffices for the construction.

Make $S\cup X$ the root bag. For each component $C'$ of $G[C\setminus X]$
call the algorithm on $C'$ and attach its root to this bag.
Every neighbor of $C'$ outside $C'$ belongs to $S\cup X$.
All such neighbors outside $X$ belong to a single group, if there
are any, since they are connected through $C'$ in $G[U]\sminus X$.
Consequently, by taking covers of $X$ and of that group,
\[
     \cost(N_G(C'))\le b+\tfrac23 W\le b+\tfrac23(3b)=3b.
\]
This proves the invariant even when the cut returned by the algorithm
differs from the bag used to prove existence. Since $v\in C\cap X$, the child components are disjoint proper
subsets of $C$, none containing $v$. We can therefore charge each call
to a distinct vertex, choosing any vertex of $C$ if all guesses fail.
Thus there are at most $|\nodes(H)|$ calls.

We prove correctness by induction on $|C|$. Failure in a child implies
$\mathrm{fhw}(H[U])>b$ by restriction. Otherwise the new bag costs at
most $4b$. Any restricted edge not contained in this bag meets some $C'$ and
lies in $C'\cup N_G(C')$, so is covered in that child. A vertex of the
new bag occurs in a child only if it belongs to $N_G(C')$, hence to the
child's root bag. All other vertices occur in just one child. This proves
connectedness also when there are no children. The argument applies
at the empty root as well.

\subsection{Finding the cut}

Compute $r_H=\max_e|e|\le r$ and put $k=\min\{|\nodes(H)|,\lfloor br_H\rfloor\}$.
For any vertex set $Y$ and optimal cover $w$ we have
\begin{equation}\label{eq:fhw-rank-bound}
 |Y|\le\sum_e|e\cap Y|w_e\le r_H\cost(Y).
\end{equation}
Thus any feasible $X$ has $|X|\le k$, and $|S|\le 3br_H$. There are at most
$|\nodes(H)|3^{3br_H}$ guesses per call. We compute group costs
by rational linear programming~\cite[Theorem~13.4]{Schrijver1986}.
The incidence matrices have polynomial encoding length. Computing $k$
and comparing rational costs with $b$ and $2W/3$ take
$(N+\ell)^{O(1)}$ bit operations.

\paragraph{Forcing the guessed vertices.}
In $H[U]$ contract $L_1,L_2$ to fresh terminals $s,t$, respectively,
as in Razgon~\cite[Definitions~2 and~7]{Razgon}. Include both terminals even for empty groups.
Remove duplicate vertices within each edge and retain its identifier.
For each $z\in D\cup\{v\}$ add the edges $\{s,z\},\{z,t\}$. Apply
Theorem~\ref{thm:main} with terminals $s,t$ and cap $k$ to the resulting
hypergraph of incidence-list size $O(N)$.

Every $s,t$-separator contains $D\cup\{v\}$ since it meets each path
$s,z,t$. Deleting these vertices isolates the terminal of an empty group.
For any candidate $X$ containing these vertices and disjoint
from the groups, a path between the groups avoiding $X$
gives an $s,t$-path by taking a shortest such path and replacing its
endpoints. Conversely an $s,t$-edge comes from an edge meeting both
groups. For a longer simple $s,t$-path avoiding $X$, lift its first and last edges
to their original endpoints in the two groups. All internal adjacencies
are unchanged. This proves the equivalence with~\eqref{eq:width-choice}.

Contraction preserves all incidences on eligible vertices. Each added edge
has only one eligible vertex $z$, so we can transfer its weight to any
original edge containing $z$. Conversely, extend any original cover by
zero on the added edges. Thus Theorem~\ref{thm:main} finds a separator
of cost at most $b$ exactly when the guess admits a solution.
The cap follows from~\eqref{eq:fhw-rank-bound} before adding edges.
Counting all guesses in all calls gives
$2^{O((br)^2\log(br+2))}(N+\ell)^{O(1)}$ bit operations.

\paragraph{Comparison with Razgon's construction.}
Razgon~\cite[Corollary~2 and Lemma~15]{Razgon} writes a disjunction
over hypergraphs on $q\le br$ vertices of rank at most $r$ and cover
cost at most $b$. For integer $r\ge1$ and $b\ge1$, take $q=r$ and include the
edge of all vertices. The cost is one for every choice of the other
$2^r-2$ possible nonempty edges, giving at least $2^{2^r-2}/r!$ alternatives
up to renaming. Since each alternative only requires the listed edges
to occur, Lemma~\ref{vtwo:sparse} allows us to keep at most $q$ edges
per pattern, giving $2^{O((br)^2)}$ patterns in all.
It remains to evaluate the formula, for which Razgon~\cite[proof of Theorem~10]{Razgon}
uses Courcelle's theorem. The bound in Theorem~\ref{thm:fhw-approx} includes finding the cuts and
constructing all bags.

\end{document}